\documentclass[conference]{IEEEtran}
\usepackage{graphicx} 
\usepackage{amsmath}
\usepackage{algorithm}
\usepackage{algpseudocodex}
\usepackage{amsthm}
\usepackage{float}
\usepackage{placeins}
\usepackage{stfloats}
\usepackage{balance}
\usepackage{etoolbox}
\usepackage{amssymb}
\usepackage{hyperref}
\usepackage{booktabs}
\usepackage{xcolor}
\usepackage{tikz}
  \usetikzlibrary{positioning}
\usepackage{pgfplots}
\usepgfplotslibrary{groupplots}
\usepgfplotslibrary{fillbetween}
\usepgfplotslibrary{statistics}
  \pgfplotsset{compat=1.18}
\newcommand{\PaperGraphs}{38}
\newcommand{\PaperKonect}{29}
\newcommand{\PaperAmazon}{9}
\newcommand{\PaperPivot}{9}
\newcommand{\PaperFeasTop}{9}
\newcommand{\PaperFeasSettings}{10}
\newcommand{\PaperMatchClique}{85.8\%}
\newcommand{\PaperMatchAco}{90.5\%}
\newcommand{\PaperGapAco}{2\%}
\newcommand{\PaperSlowAco}{9.7--84.1}
\newcommand{\PaperMatchDouble}{92.9\%}
\newcommand{\PaperBetterDouble}{13.4\%}
\newcommand{\PaperSlowDouble}{1.5--24.4}
\newcommand{\PaperBeatLow}{3}
\newcommand{\PaperBeatLowClique}{62.7--76.3\%}
\newcommand{\PaperBeatLowAco}{58.7--73.7\%}
\newcommand{\PaperBeatHigh}{5}
\newcommand{\PaperBeatHighClique}{23.7--31.6\%}
\newcommand{\PaperBeatHighAco}{34.2--42.1\%}
\newcommand{\PaperWorseClique}{23.7\%}
\newcommand{\PaperWorseAt}{3, 8}
\newcommand{\PaperOvertake}{4}
\newcommand{\PaperOvertakeAco}{24.6\%}
\newcommand{\PaperOvertakeClique}{22.8\%}
\newcommand{\PaperDoubleMax}{5}
\newcommand{\PaperDoubleBand}{14.3--17.3\%}
\newcommand{\PaperDoubleBin}{[10^{4}, 10^{5})}
\newcommand{\PaperDoubleLarge}{27.6\%}
\newcommand{\PaperSmallBin}{[10, 10^{2})}
\newcommand{\PaperSmallWin}{91.7\%}

\usepackage[margin=1in]{geometry}


\title{Finding $k$-MDB on Bipartite Graphs}
\author{\IEEEauthorblockN{Kiyaan Pillai}
\and
\IEEEauthorblockN{David Perkins}
\IEEEauthorblockA{Colgate University}}
\date{October 2026}

\makeatletter
\algdef{SE}[FORPAR]{ForPar}{EndForPar}[1]%
{\algpx@startIndent\algpx@startCodeCommand\textbf{parallel for each}\ #1\ \algorithmicdo}%
{\algpx@endIndent\algpx@startCodeCommand\algorithmicend\ \textbf{parallel for each}}%

\ifbool{algpx@noEnd}{%
\algtext*{EndForPar}%
\apptocmd{\EndForPar}{\algpx@endIndent}{}{}%
}{}%

\pretocmd{\ForPar}{\algpx@endCodeCommand}{}{}
\ifbool{algpx@noEnd}{%
\pretocmd{\EndForPar}{\algpx@endCodeCommand[1]}{}{}%
}{%
\pretocmd{\EndForPar}{\algpx@endCodeCommand[0]}{}{}%
}%

\algrenewcomment[1]{%
	\ifbool{algpx@rightComments}{%
		\settowidth{\algpx@tmpLen}{\algpx@commentString{#1}}%
		\tabto{\CurrentLineWidth}%
		\ifdimcomp{\algpx@tmpLen}{<}{\dimexpr \linewidth - \TabPrevPos \relax}{%
			\tabto{\dimexpr \linewidth - \algpx@tmpLen \relax}%
			\algpx@commentString{#1}%
		}{%
			\par\noindent
			\ifdimcomp{\algpx@tmpLen}{<}{\linewidth}{%
				\makebox[\linewidth][r]{\algpx@commentString{#1}}%
			}{%
				\parbox[t]{\linewidth}{\raggedleft\algpx@commentString{#1}}%
			}%
		}%
	}{%
		\algpx@commentString{#1}%
	}%
	\ignorespaces
}
\makeatother

\begin{document}
\maketitle

\begin{abstract}
Given a bipartite graph, the NP-hard maximum $k$-defective edge biclique ($k$-MDB) problem asks for the subgraph with the most edges in which each side has at least $\theta$ vertices and at most $k$ edges are missing from a complete biclique. We test three new heuristics with different cost-quality tradeoffs: two deterministic methods and an ant colony optimization (ACO) method. They significantly outperform the only previous heuristic when $\theta - k$ is small ($\theta - k \leq 4$), and the previous heuristic remains sufficient when $\theta - k \geq 5$. We also introduce graph reductions that remove substantially more of the graph than the existing common-neighbor reduction.
\end{abstract}

\section{Introduction}

Bipartite graphs can model user-product behavior, person-place interaction, and more. The maximum edge biclique problem aims to identify the biclique with the most edges on a bipartite graph. The problem has applications in online recommendation systems, fraud detection, and community detection~\cite{cui}. However, real-world data often introduces noise to graphs, and structures with relatively few missing connections may still be relevant. A biclique that is allowed up to $k$ missing edges, or a $k$-defective biclique ($k$-DB), can overcome this real-world noise.

Similar dense subgraph models provide precedent for the $k$-MDB. In unipartite graphs, \emph{defective cliques}, cliques that are missing up to a certain number of edges, have been used to recover nearly complete structures from noisy biological interaction graphs~\cite{yu2006}. On bipartite graphs, relaxed models include $k$-biplexes, which permit each vertex up to $k$ nonneighbors in the biplex~\cite{yu2023}, and quasi-bicliques, which allows a maximum of $\gamma\%$ edges to be missing~\cite{ignatov2020,sim2009}. Wang et al.~\cite{wang2025} studied the problem of finding a $k$-defective biclique with the largest vertex count rather than edge count, which is also an NP-hard problem. The problem we study is similar to theirs, but it maximizes the number of edges. The $k$-defective maximum edge biclique generalizes to the maximum edge biclique when $k = 0$~\cite{cui,wang2025}.

Maximizing edge count alone is not enough for real-world interpretability. Without a lower bound on each side's size, the optimum is often a lopsided subgraph with many edges but little practical significance. In the case of fraud, a single popular item purchased by thousands of unrelated users could be a massive biclique with one vertex opposite many others, but it signals mass-market demand rather than a coordinated ring. We therefore seek only bicliques where both sides have at least $\theta$ vertices.

Ant Colony Optimization is a natural metaheuristic to apply to the $k$-defective, originally proposed by Dorigo et al.~\cite{dorigo1996}. We introduce an ACO heuristic for the maximum edge $k$-defective biclique problem, as well as two deterministic heuristics that beat the $\theta$-heuristic on several types of graphs.

The maximum edge $k$-defective biclique is an emerging NP-hard problem. To our knowledge, the $\theta$-heuristic of Cui et al.~\cite{cui} is the only published heuristic algorithm for this problem and is therefore the only baseline in the literature. Additionally, to speed up heuristics and brute-force searches, we propose novel reduction methods. By mapping a single set of disjoint vertices onto a unipartite graph, we can significantly reduce graph size.

\section{Definitions}

Define a bipartite graph as a graph $G = (U, V, E)$, where $U$ and $V$ are two disjoint sets of vertices such that $|U| \leq |V|$, and $E \subseteq U \times V$ is the set of edges between $U$ and $V$. We use $u$ to refer to a vertex that lies on the $U$ side, $v$ for a vertex on the $V$ side, $z$ to refer to a vertex on either side, and $n$ to refer to $|U| + |V|$. Let $S = (U_S, V_S)$ denote a set of vertices where $U_S \subseteq U$ and $V_S \subseteq V$. Let $E_S = \{(u, v) \mid u \in U_S \wedge v \in V_S \wedge (u, v) \in E \}$ be the set of edges in a subgraph $S$. Define $\bar{E}_S = \{(u, v) \mid u \in U_S \wedge v \in V_S \wedge (u, v) \not\in E \}$ be the set of non-edges in a subgraph. Define the neighbors of a vertex $z$ in a subgraph $S$ as $N_S(z) = \{w \in S \mid \{w, z\} \in E_S\}$. Define the nonneighbors of a vertex as $\bar{N}_S(z) = \{w \in S \mid (w, z) \not\in E_S\}$. Define the degree of a vertex as $d_S(z) = |N_S(z)|$, and the nondegree as $\bar{d}_S(z) = |\bar{N}_S(z)|$.

Let a $k$-defective biclique be a subgraph $S$ where $|\bar{E}_S| \leq k$. Define a $\theta$-feasible $k$-DB as a subgraph $S = (U_S, V_S)$ such that $|U_S| \geq \theta$ and $|V_S| \geq \theta$ for a user-defined minimum size side $\theta$. Define the maximum $k$-MDB as the $\theta$-feasible $k$-DB with the largest number of edges in a graph $G$. We require that $\theta > k$ so that vertices must be connected to at least one vertex in the subgraph to be included in a $k$-MDB. The maximum clique reduces to the $k$-MDB, making the optimization variant of the latter NP-hard~\cite{cui}.

\section{Methods}

\subsection{Baseline Heuristic}

As a baseline against our proposed algorithms, we implement the approach proposed by Cui et al.~\cite{cui}. These authors observe that many $\theta$-feasible $k$-DB have one side with exactly $\theta$ vertices. They therefore propose a heuristic that expands one side of the graph to $\theta$ vertices while peeling vertices on the other side to respect the $k$ constraint. The $\theta$-heuristic has a time complexity of $\mathcal{O}(\theta n + |E|)$~\cite{cui}.

\FloatBarrier

\subsection{Graph Reduction Techniques}

Cui et al.~\cite{cui} propose common-neighbor reduction (CNR), which discards same-side vertex pairs with fewer than $\theta - k$ common neighbors, as well as any remaining vertex with degree less than $\theta - k$. We observe that CNR shrinks real-world graphs significantly, and use it as the base for the two reductions below. Both are slower than CNR, but they prune far more of the graph.

\begin{figure}[!t]
  \centering
  \begin{tikzpicture}
  \definecolor{reduceS0}{RGB}{31,119,180}
  \definecolor{reduceS1}{RGB}{255,127,14}
  \definecolor{reduceS2}{RGB}{44,160,44}
  \begin{groupplot}[
    group style={group size=2 by 2,
      horizontal sep=1.15cm, vertical sep=1.05cm},
    scale only axis,
    width=0.30\columnwidth,
    height=0.24\columnwidth,
    grid=major,
    major grid style={black!22, thin},
    tick align=outside,
    tick style={black, thin},
    tick label style={font=\scriptsize, inner sep=1pt},
    label style={font=\scriptsize},
    title style={font=\scriptsize, inner sep=1pt},
    ylabel near ticks,
  ]
  \nextgroupplot[
    xmin=0.55, xmax=6.45,
    xtick={1,2,3,4,5,6},
    ymin=56.4221, ymax=100.0000,
    ytick={60,70,80,90,100},
    xlabel={$k$},
    title={$\theta = 8$},
    ylabel={Nodes removed (\%)},
    legend to name=reduceSweep,
    legend columns=-1,
    legend style={font=\scriptsize, draw=none, fill=none,
      /tikz/every even column/.append style={column sep=0.5em}},
  ]
  \addplot[semithick, mark=*, mark size=1.5pt, color=reduceS0, mark options={solid, fill=reduceS0, draw=reduceS0}] coordinates {(1,99.3996) (2,97.2600) (3,93.9129) (4,87.9606) (5,83.5660) (6,59.6204)};
  \addlegendentry{CNR}
  \addplot[semithick, mark=triangle*, mark size=1.5pt, color=reduceS1, mark options={solid, fill=reduceS1, draw=reduceS1}] coordinates {(1,99.4945) (2,98.9887) (3,98.2529) (4,97.0861) (5,95.1903) (6,87.5183)};
  \addlegendentry{Once}
  \addplot[semithick, mark=square*, mark size=1.5pt, color=reduceS2, mark options={solid, fill=reduceS2, draw=reduceS2}] coordinates {(1,99.5148) (2,99.5423) (3,98.3926) (4,97.1665) (5,95.2602) (6,87.5183)};
  \addlegendentry{Full}
  \nextgroupplot[
    xmin=4.55, xmax=10.45,
    xtick={5,6,7,8,9,10},
    ymin=56.4221, ymax=100.0000,
    ytick={60,70,80,90,100},
    xlabel={$\theta$},
    title={$k = 3$},
    yticklabels={},
  ]
  \addplot[semithick, mark=*, mark size=1.5pt, color=reduceS0, mark options={solid, fill=reduceS0, draw=reduceS0}] coordinates {(5,68.3855) (6,87.2949) (7,97.4225) (8,98.9787) (9,99.3821) (10,99.5546)};
  \addplot[semithick, mark=triangle*, mark size=1.5pt, color=reduceS1, mark options={solid, fill=reduceS1, draw=reduceS1}] coordinates {(5,89.8011) (6,96.4992) (7,98.5294) (8,99.4507) (9,99.5991) (10,99.5616)};
  \addplot[semithick, mark=square*, mark size=1.5pt, color=reduceS2, mark options={solid, fill=reduceS2, draw=reduceS2}] coordinates {(5,89.8011) (6,95.5017) (7,98.8912) (8,99.4507) (9,99.5991) (10,99.5585)};
  \nextgroupplot[
    xmin=0.55, xmax=6.45,
    xtick={1,2,3,4,5,6},
    ymin=25.3544, ymax=100.0000,
    ytick={40,60,80,100},
    xlabel={$k$},
    ylabel={Edges removed (\%)},
  ]
  \addplot[semithick, mark=*, mark size=1.5pt, color=reduceS0, mark options={solid, fill=reduceS0, draw=reduceS0}] coordinates {(1,97.6190) (2,94.6074) (3,82.8767) (4,66.2157) (5,52.5641) (6,30.7917)};
  \addplot[semithick, mark=triangle*, mark size=1.5pt, color=reduceS1, mark options={solid, fill=reduceS1, draw=reduceS1}] coordinates {(1,98.1743) (2,97.0426) (3,96.0943) (4,91.1596) (5,87.8572) (6,78.0243)};
  \addplot[semithick, mark=square*, mark size=1.5pt, color=reduceS2, mark options={solid, fill=reduceS2, draw=reduceS2}] coordinates {(1,98.6608) (2,98.1055) (3,96.3990) (4,94.1797) (5,87.8854) (6,78.0263)};
  \nextgroupplot[
    xmin=4.55, xmax=10.45,
    xtick={5,6,7,8,9,10},
    ymin=25.3544, ymax=100.0000,
    ytick={40,60,80,100},
    xlabel={$\theta$},
    yticklabels={},
  ]
  \addplot[semithick, mark=*, mark size=1.5pt, color=reduceS0, mark options={solid, fill=reduceS0, draw=reduceS0}] coordinates {(5,39.7275) (6,78.3074) (7,88.1210) (8,97.3909) (9,96.6879) (10,98.5783)};
  \addplot[semithick, mark=triangle*, mark size=1.5pt, color=reduceS1, mark options={solid, fill=reduceS1, draw=reduceS1}] coordinates {(5,85.0330) (6,90.6974) (7,96.8412) (8,97.9175) (9,98.6022) (10,98.6282)};
  \addplot[semithick, mark=square*, mark size=1.5pt, color=reduceS2, mark options={solid, fill=reduceS2, draw=reduceS2}] coordinates {(5,83.8053) (6,89.9101) (7,96.8763) (8,97.9947) (9,98.7580) (10,98.6282)};
  \end{groupplot}
  \node[anchor=north, inner sep=0pt] at ([yshift=-2pt]current bounding box.south) {\pgfplotslegendfromname{reduceSweep}};
  \end{tikzpicture}
  \caption{Median percentage of nodes and edges removed as $k$ and $\theta$ vary.}
  \label{fig:reduce-sweep}
\end{figure}
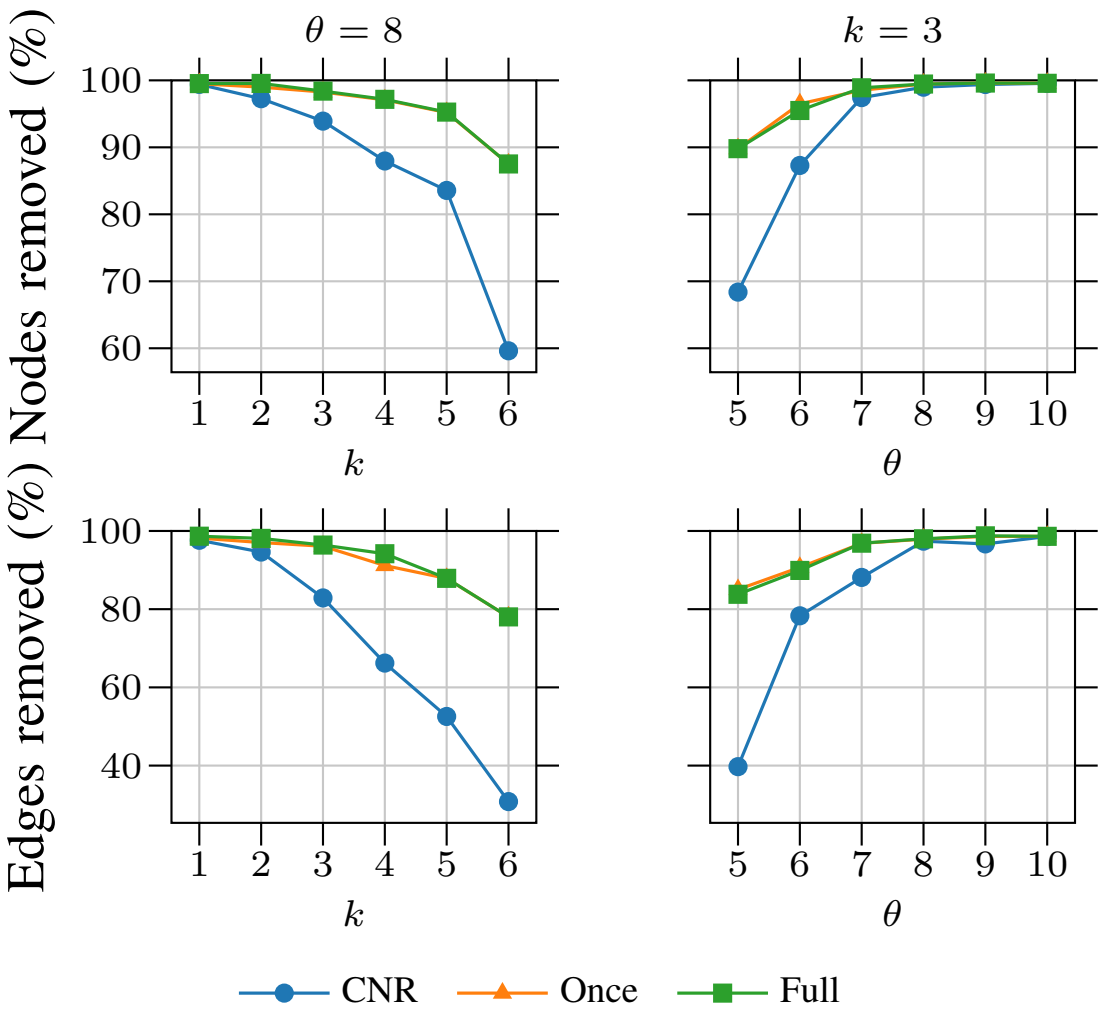

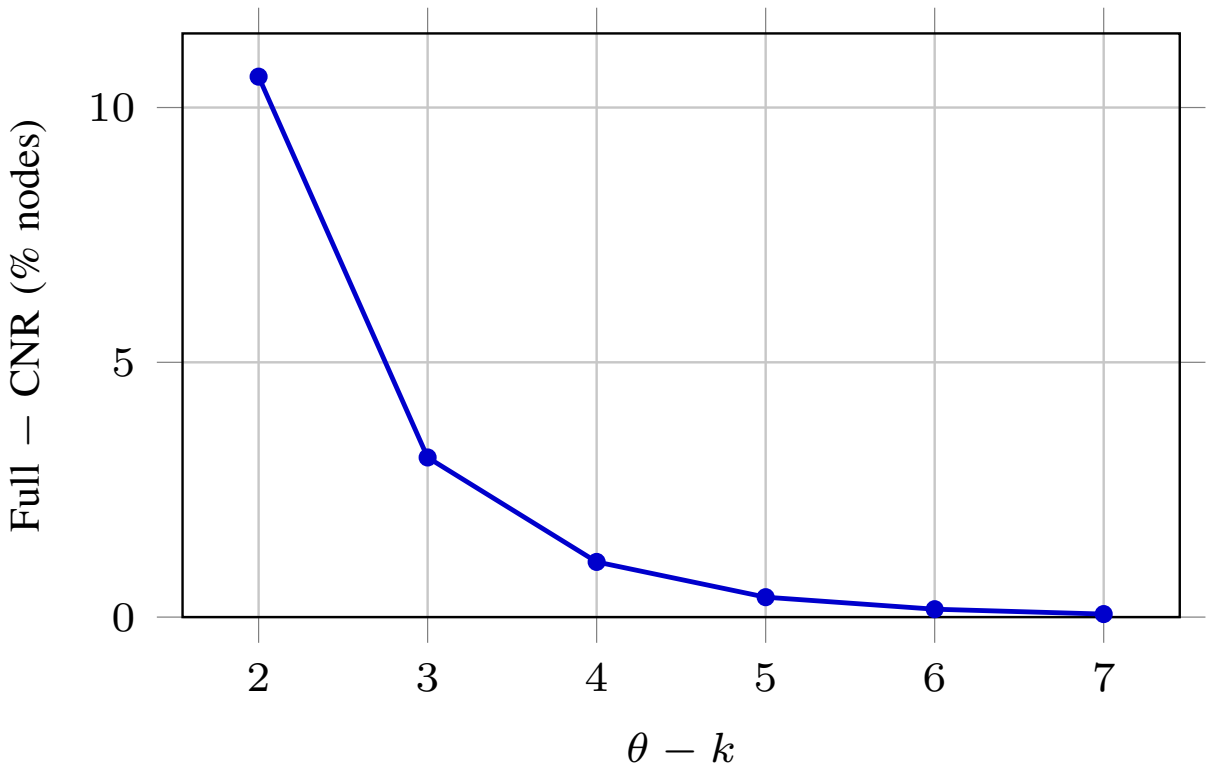
\begin{figure}[!t]
  \centering
  \resizebox{\linewidth}{!}{%
  \begin{tikzpicture}
  \begin{axis}[
    width=0.92\columnwidth,
    height=0.62\columnwidth,
    xlabel={$\theta - k$},
    ylabel={Full $-$ CNR (\% nodes)},
    ylabel style={align=center},
    label style={font=\scriptsize},
    tick label style={font=\scriptsize},
    grid=major,
    major grid style={black!22, thin},
    tick align=outside,
    xmin=1.55, xmax=7.45,
    xtick={2,3,4,5,6,7},
    ymin=0.0000, ymax=11.4542,
    ytick={0,5,10},
  ]
  \addplot[solid, thick, mark=*, mark size=1.1pt, blue!80!black] coordinates {(2,10.6057) (3,3.1326) (4,1.0828) (5,0.3907) (6,0.1549) (7,0.0594)};
  \end{axis}
  \end{tikzpicture}%
  }
  \caption{Difference between the percent of nodes removed by the full reduction and by common-neighbor reduction, against $\theta - k$. Each point averages the cross-graph medians of every recorded $(k, \theta)$ with that value of $\theta - k$.}
  \label{fig:reduce-gap}
\end{figure}

\subsubsection{One-Sided Representation}
\label{sec:one-sided-representation}

A maximal $k$-DB is determined by the vertices on one of its sides. Fix $U_S \subseteq U$ with $|U_S| > k$. For $v \in V$, let its cost be the number of non-edges between $v$ and $U_S$:
\[
c(v \mid U_S) = |U_S| - |N(v) \cap U_S|.
\]
Because the non-edges of $v \in V$ are disjoint, the cost of a subset $V_S \subseteq V$ is $\sum_{v \in V_S}c(v \mid U_S)$. The best choice of $V_S$ is then to sort $V$ by cost and add vertices in ascending order until the total cost exceeds $k$. Both the reductions and ACO can therefore search over subsets of one side only. The edge count of the full biclique follows from the greedy fill.

\begin{algorithm}[H]
\caption{Greedy Fill}
\label{alg:greedy-fill}
\begin{algorithmic}[1]
   \Require $G = (U, V, E)$; $U_S \subseteq U$; $k$
   \Ensure $(U_S, V_S)$ with the most edges among all $k$-DB with left side $U_S$

   \State $c(v) \gets |U_S| - |N(v) \cap U_S|$ \textbf{for each} $v \in V$
   \State sort $V$ by $c$ ascending; \quad $V_S \gets \emptyset$; \quad $b \gets k$
   \For{$v \in V$ in sorted order}
       \If{$c(v) > b$ \textbf{or} $c(v) = |U_S|$} \textbf{break} \EndIf
       \State $V_S \gets V_S \cup \{v\}$; \quad $b \gets b - c(v)$
   \EndFor
   \State \Return $(U_S, V_S)$
\end{algorithmic}
\end{algorithm}

The naive time complexity of \ref{alg:greedy-fill} is $\mathcal{O}(|E| + |V|\log|V|)$, where the second term comes from sorting $V$ by cost. However, a memoized approach can reduce the time complexity of greedy fill as a subgraph is incrementally added. By keeping track of the degree of every candidate vertex in a subgraph $U_S \subseteq U$, the cost of computing $N_S(v)$ for a given vertex $v$ goes from $\mathcal{O}(d_S(v))$ to $\mathcal{O}(1)$, and therefore the memoized complexity of \ref{alg:greedy-fill} is $\mathcal{O}(d(v) + |V|\log|V|)$ when adding a vertex $v$.

\subsubsection{\texorpdfstring{$\theta$}{θ} Neighbor Reduction}

Let $C(z, z') = N(z) \cap N(z')$ be the common neighbors of two same-side vertices.

\newtheorem{lemma-theta-k-cn}{Two same-side vertices $z$ and $z'$ in a $k$-DB must have $|C(z, z')| \geq \theta - k$. Because there are at least $\theta$ opposite side vertices, if $|C(z, z')| < \theta - k$, there are $\theta - (\geq \theta - k) = \geq k$ missing edges, which is a contradiction.}
\label{lemma:theta-k-cn}
\newtheorem{lemma-max-delta-k}{Let $D = (U_D, V_D)$ be a $k$-DB. A single vertex can contribute at most $k$ missing edges, so a $k$-DB with vertex $u$ must satisfy $|V_D| \leq \Delta_U + k$ and $|U_D| leq \Delta_V + k$. Therefore, the largest number of nodes in a $k$-MDB is $\Delta_U + \Delta_V + k = \mathcal{O}(\Delta + k)$.}
\label{lemma:max-delta-k}

By Lemma \ref{lemma:theta-k-cn}, two vertices $u$ and $u'$ in a $k$-MDB must have at least $\theta - k$ common neighbors. Define the mapped graph $H = (U, \tilde{E})$, where $uu' \in \tilde{E}$ if $|C(u, u')| \ge \theta - k$, where a missing edge implies two vertices cannot be in the same $k$-DB. Let $C_H(u, u') = N_H(u) \cap N_H(u')$ be the set of common neighbors of two vertices in $H$.

If a group of vertices is in a $k$-DB, then there must be an edge between each pair of vertices in the group. Therefore, in any $k$-DB $D$, $U_D$ is a clique of at least $\theta$ vertices in $H$. This gives two pruning rules:
\begin{itemize}
   \item A vertex $u$ with $d_H(u) < \theta - 1$ in $H$ cannot be in a clique of size $\theta$, and can be removed.
   \item An edge $uu'$ where $|C_H(u, u')| < \theta - 2$ can also be removed.
\end{itemize}

Each removal can lower the degrees of other vertices, so both rules are applied until no vertex or edge changes.

\subsubsection{Missing Edge Reduction}
\label{sec:missing-edge-reduction}

On the remaining edges of $H$, assign a weight
\[
\omega(u, u') = \max\bigl(0,\ \theta - |C(u, u')|\bigr).
\]
$|C(u, u')|$ is the largest number of edges that $u$ and $u'$ could contribute to a $k$-DB. $|V_D| \geq \theta$, so a lower bound on the number of missing edges that $u$ and $u'$ contribute to $D$ is $\theta - |C(u, u')|$. Because this is a lower bound, we floor this estimate at 0.

Take three vertices $u, u', u'' \in U_D$. $\omega(u, u')$ is the number of missing edges that $u$ and $u'$ would contribute, but $\omega(u, u') + \omega(u, u'') +\omega(u', u'')$ would overcount. For instance, if on a bipartite graph with three vertices each there is only one missing edge, the missing edge would be counted twice: once for $uu'$ and once for $uz$. For a given $u$, its missing edges may be overcounted on any other edge it's connected to. For a triple $T = \{u, u', u''\}$, a missing edge in $G$ incident to $u$ lies in $\omega(u, u')$ and $\omega(u, u'')$. Similar logic can be applied to $u'$ and $u''$. This gives $\omega(u, u') + \omega(u, u'') + \omega(u', u'') \le 2|\bar{E}|$, and therefore
\[
|\bar{E}(D)| \ge \tfrac{1}{2}\bigl(\omega(u, u') + \omega(u, z) + \omega(u', z)\bigr)
\]
Since $|U_D| \ge \theta \ge 3$, every $k$-DB containing $u$ and $u'$ contains some $z \in C_H(u, u')$, where $C_H$ is the common neighborhood in $H$. We therefore prune the edge $uu'$ if
\[
\min_{u'' \in C_H(u, u')} \tfrac{1}{2}\bigl(\omega(u, u') + \omega(u, u'') + \omega(u', u'')\bigr) > k.
\]
As with $\theta$ neighbor reduction, this is repeated until the graph stops changing, since removing edges changes common neighborhoods and weights.

\subsubsection{Maximum Shared Neighbor Edges}

Take the same mapped graph. Update the weight \[w(u, u') = |C(u, u')|\]

This is the maximum number of edges that two vertices could contribute to a $k$-DB. Let $M = \theta^2 - k$ be a lower bound on the number of edges in the $k$-DB. For each vertex $u$, take the largest $\binom{\theta}{2}$ edges of $E(N(u))$ by their edge weights. If the sum of those edge weights is less than or equal to the lower edge bound, prune that vertex.

Table~\ref{tab:reduce-summary} lists the median percent of nodes and edges removed and the median wall time of each reduction. It compares CNR, CNR followed by a single pass of $\theta$-neighbor reduction and maximum shared neighbor edge reduction (Once), and CNR followed by $\theta$-neighbor reduction repeated until no further changes occur, plus maximum shared neighbor edge reduction (Full).

\begin{table}[H]
\centering
\setlength{\abovecaptionskip}{1pt}
\setlength{\belowcaptionskip}{0pt}
\caption{Median percent of nodes ($n\%$) and edges ($e\%$) removed and reduction times}
\label{tab:reduce-summary}
\scriptsize
\setlength{\tabcolsep}{2pt}
\setlength{\aboverulesep}{0.12ex}
\setlength{\belowrulesep}{0.12ex}
\setlength{\cmidrulesep}{0pt}
\renewcommand{\arraystretch}{0.9}
\begin{tabular}{@{}rr rrr rrr rrr@{}}
\toprule
& & \multicolumn{3}{c}{CNR}& \multicolumn{3}{c}{Once}& \multicolumn{3}{c}{Full} \\
\cmidrule(lr){3-5}\cmidrule(lr){6-8}\cmidrule(lr){9-11}
$k$ & $\theta$ & $n\%$ & $e\%$ & $t$ & $n\%$ & $e\%$ & $t$ & $n\%$ & $e\%$ & $t$ \\
\midrule
1 & 8 & \textbf{99.6} & \textbf{99.1} & 0.004 & \textbf{99.6} & \textbf{99.1} & 0.021 & \textbf{99.6} & \textbf{99.1} & 0.018 \\
2 & 5 & 87.4 & 78.4 & 0.007 & \textbf{96.7} & \textbf{94.2} & 0.035 & \textbf{96.7} & 92.5 & 0.051 \\
2 & 8 & 99.5 & 97.3 & 0.005 & 99.5 & 98.0 & 0.027 & \textbf{99.6} & \textbf{99.1} & 0.024 \\
3 & 5 & 68.4 & 39.7 & 0.008 & \textbf{89.8} & \textbf{85.0} & 0.041 & \textbf{89.8} & 83.8 & 0.055 \\
3 & 6 & 87.3 & 78.3 & 0.007 & \textbf{96.5} & \textbf{90.7} & 0.045 & 95.5 & 89.9 & 0.049 \\
3 & 7 & 97.4 & 88.1 & 0.006 & 98.5 & 96.8 & 0.025 & \textbf{98.9} & \textbf{96.9} & 0.054 \\
3 & 8 & 99.0 & 97.4 & 0.006 & \textbf{99.5} & 97.9 & 0.026 & \textbf{99.5} & \textbf{98.0} & 0.025 \\
3 & 9 & 99.4 & 96.7 & 0.003 & \textbf{99.6} & 98.6 & 0.019 & \textbf{99.6} & \textbf{98.8} & 0.027 \\
3 & 10 & \textbf{99.6} & \textbf{98.6} & 0.003 & \textbf{99.6} & \textbf{98.6} & 0.017 & \textbf{99.6} & \textbf{98.6} & 0.020 \\
4 & 8 & 97.4 & 88.1 & 0.007 & 98.6 & 95.9 & 0.028 & \textbf{99.4} & \textbf{96.9} & 0.027 \\
5 & 8 & 87.3 & 77.9 & 0.009 & \textbf{96.0} & \textbf{90.6} & 0.044 & \textbf{96.0} & \textbf{90.6} & 0.045 \\
6 & 8 & 59.6 & 30.8 & 0.008 & \textbf{87.5} & \textbf{78.0} & 0.037 & \textbf{87.5} & \textbf{78.0} & 0.055 \\
\bottomrule
\end{tabular}
\end{table}

\subsection{Double-Greedy Algorithm}

\begin{algorithm}[H]
\caption{Double-Greedy Algorithm for $k$-MDB}
\label{alg:double-greedy}
\begin{algorithmic}[1]
   \Require $G = (U, V, E)$; $k$, $\theta$
   \Ensure $S = (U_S, V_S)$, a $k$-DB of $G$

   \State $z \gets \operatorname*{arg\,max}_{x \in U \cup V} d_G(x)$
   \State $S \gets (\{z\}, N(z))$ \textbf{if} $z \in U$ \textbf{else} $(N(z), \{z\})$

   \While{true}
       \If{$\min(|U_S|, |V_S|) < \theta$}
           \State $P \gets U \setminus U_S$ \textbf{if} $|U_S| \le |V_S|$ \textbf{else} $V \setminus V_S$
           \Comment{only grow the smaller side}
       \Else
           \State $P \gets (U \cup V) \setminus S$
       \EndIf

       \State $C \gets \{z \in P : |\bar{E}(S \cup \{z\})| \le k\}$
       \Comment{$k$-feasible candidates}
       \If{$C = \emptyset$}
           \State \textbf{break}
       \EndIf

       \State $z^* \gets \operatorname*{arg\,max}_{z \in C} |E(S \cup \{z\})|$
       \State $S \gets S \cup \{z^*\}$
       \Comment{$z^*$ joins $U_S$ if $z^* \in U$, else $V_S$}
   \EndWhile

   \State \Return $S$
\end{algorithmic}
\end{algorithm}

\subsubsection{Theoretical Time Complexity}
By tracking $d_S$ for each vertex, adding a new vertex $z$ to the subgraph only requires updating the subgraph degree counts for $N(z)$. Therefore, the maximum number of updates needed when adding nodes to the subgraph is $\mathcal{O}(|E|)$. By Lemma~\ref{lemma:max-delta-k}, the number of nodes visited when building a valid solution is $\mathcal{O}(\min(\Delta + k, |V|))$, and each iteration considers a worst-case of $n$ candidate nodes. Therefore, an optimized complexity is $\mathcal{O}(\min(\Delta + k, |V|) \times n + |E|)$, with space $\mathcal{O}(n)$.

\subsection{Mapped Clique}

\begin{algorithm}[H]
\caption{Mapped Clique}
\label{alg:clique-edge}
\begin{algorithmic}[1]
   \Require $G = (U, V, E)$ with $|U| \le |V|$; $k$, $\theta$
   \Ensure $D = (U_D, V_D)$, a $k$-DB of $G$

   \State $H \gets (U, \tilde{E})$ with $uu' \in \tilde{E}$ iff $|C(u,u')| \ge \theta - k$
   \Comment{weight $\omega(uu') = |C(u,u')|$}
   \State $uu' \gets \operatorname*{arg\,max}_{e \in \tilde{E}} \omega(e)$
   \State $S \gets \{u, u'\}$; \quad $x \gets \operatorname*{arg\,max}_{y \in S} d_H(y)$
   \State $D \gets \emptyset$
   \While{true}
       \State $R \gets N_H(x) \setminus S$
       \If{$R = \emptyset$}
           \State $R \gets N_H(S) \setminus S$
           \Comment{fall back to the whole frontier}
       \EndIf
       \If{$R = \emptyset$} \textbf{break} \EndIf

       \State $(s, p) \gets \operatorname*{arg\,max}_{s \in S,\, p \in R,\, sp \in \tilde{E}} \omega(sp)$
       \State $T \gets \textsc{GreedyFill}(S \cup \{p\})$
       \If{$|V_T| \ge \theta$}
           \State $S \gets S \cup \{p\}$; \quad $x \gets p$
           \If{$|S| \geq \theta$ \textbf{and} $|E(T)| > |E(D)|$}
               \State$D \gets T$
           \EndIf
       \Else
           \State remove $p$ from $H$
           \Comment{infeasibility is monotone in $S$}
       \EndIf
   \EndWhile

   \State \Return $D$
\end{algorithmic}
\end{algorithm}

\subsubsection{Theoretical Time Complexity} Let $h = |\tilde{E}|$ be the number of edges in the mapped graph $H$. Building $H$ requires $|C(u,u')|$ for every pair $u,u' \in U$, which costs $\mathcal{O}(\sum_{v \in V} d(v)^2)$ to evaluate. Each node from $U$ can be considered at most once, and therefore there are $\mathcal{O}(|U|)$ iterations. In each iteration, the highest weight edge is found, which evaluates in $\mathcal{O}(h)$. Greedy Fill (Algorithm 1) can be evaluated in $O(d(p) + |V|\log|V|)$ (Section~\ref{sec:one-sided-representation}). Because Greedy Fill runs each iteration, this takes $\mathcal{O}(\sum_{p \in U}d(p) + |U||V|\log|V|) = \mathcal{O}(m + |U||V|\log|V|)$. If line 17 removes $p$ from $H$, the degree of each $u \in N(p)$ must be updated. The worst case is that every node $p$ is removed, so this step removes $\mathcal{O}(h)$ edges. The total time complexity is therefore

$$
O\left(\sum_{v \in V} d(v)^2 + |U|(h + |V|\log|V|) + |E|\right),
$$

with space $O(h + m)$. In the worst case, $h = \mathcal{O}(|U|^2)$ and $\sum_{v \in V} d(v)^2 = \mathcal{O}(|V| \cdot |U|^2)$, and since $|U| \leq |V|$, this gives $\mathcal{O}(|U|^2|V| + |U||V|\log|V| + |E|)$. When $|U| > \log|V|$, which is almost always true on practical graphs, the complexity simplifies to $\mathcal{O}(|U|^2|V| + |E|)$. Additionally, real graphs, $\sum_{v \in V} d(v)^2 \ll \mathcal{O}(|U|^2|V|)$, so the algorithm practically runs in much lower time complexity.

\subsection{ACO Algorithm}

\subsubsection{Overview of Algorithm}

ACO builds a $k$-DB with a colony of $A$ ants. Each ant grows a subgraph $S$ one vertex at a time, sampling the next vertex with probability proportional to a desirability $\eta$ that increases with subgraph degree $d_S$, global degree $d_G$, and pheromone $\tau$. An ant first considers only the $k$-feasible neighbors of its last vertex, falling back to all $k$-feasible candidates.

\subsubsection{Algorithm Pseudocode}

Algorithm~\ref{alg:aco} is the colony loop. Here, $\sigma(x) = 1/(1+e^{-x})$ denotes the standard logistic sigmoid.

\begin{algorithm}[H]
\caption{ACO for $k$-MDB}
\label{alg:aco}
\begin{algorithmic}[1]
   \Require $G$; $A$, $T$, $\rho$, $\Delta\tau$, $\text{exp}_\eta$
   \Ensure $B$, a $k$-DB of $G$
   \Function{$\eta$}{$z, S_i$}
       \State \Return $\tau(z) \times (d_S(z) + d_G(z) \times (1 - \sigma(|U_S| + |V_S|)))^{\text{exp}_\eta}$
   \EndFunction
   \State $\tau \gets \mathbf{1}$; $B \gets \emptyset$
   \For{$e = 1,\dots,T$}
       \For{$i = 1,\dots,A$ \textbf{in parallel}}
       \State $S_i \gets \emptyset$; $C \gets V(G)$
       \While{$C \neq \emptyset$}
           \State $P \gets C \cap N(z_{\mathrm{last}})$ \textbf{if} nonempty \textbf{else} $C$
           \State sample $z \in P$ with $\Pr[z] \propto \eta(z, S_i)$
           \State $S_i \gets S_i \cup \{z\}$
           \State $C \gets \{w \in C \setminus \{z\} : |\bar E(S_i \cup \{w\})| \le k\}$
       \EndWhile
       \EndFor
       \State $S^* \gets \arg\max_{S \in \{S_1,\dots,S_A\}} |E(S)|$
       \State $B \gets \arg\max_{S \in \{B, S^*\}} |E(S)|$
       \State $\tau(z) \gets \tau(z) + \Delta\tau$ \textbf{for all} $z \in S^*$
       \State $\tau \gets (1-\rho)\,\tau$
   \EndFor
   \State \Return $B$
\end{algorithmic}
\end{algorithm}

Section~\ref{sec:aco-variations} compares variations of the ACO algorithm as well as a genetic algorithm to analyze solution quality and speed.

\subsubsection{Theoretical Time Complexity}

Let $n = |U| + |V|$ and $m = |E|$ for a bipartite graph. Each ant must first examine $n$ vertices. A single vertex's neighbors may not have any $k$-feasible additions, so in the worst case, an ant must consider all vertices it can add to its subgraph at every step. By Lemma~\ref{lemma:max-delta-k}, the maximum number of vertices in a $k$-MDB is $\mathcal{O}(\min(|V|, \Delta + k))$. An ant therefore has a total cost of $\mathcal{O}(\min(|V|, \Delta + k) \times (|V| + |E|))$ per epoch. A memoized approach as described in Section~\ref{sec:one-sided-representation} can reduce this complexity to $\mathcal{O}(\min(|V|, \Delta + k) \times (|V| + \Delta))$. Ants also run independently, only syncing pheromone at the end of each epoch, so the upper time complexity is therefore $\mathcal{O}(\lceil A / p \rceil \times T \times (\min(n, \Delta + k) \times |V| + |E|))$ on a computer with $p$ processors. In practice, $\Delta + k \ll n$, so this is a more practical scale than quadratically with $n$.

\subsection{Experimental Setup}
\label{sec:experiment-description}

Unless otherwise noted, all ACO experiments use $A = 100, \rho = 0.05, \Delta\tau = 0.05, \text{exp}_\eta = 2, T = 5, R = 5$. ACO is stochastic, so we report the best solution over $R$ independent runs (referred to as replicates), each with its own ant population and pheromone state, and its runtime includes all five.

We test on \PaperGraphs{} graphs from two public collections: \PaperKonect{} from \href{http://konect.cc}{KONECT}, a standard repository of real-world bipartite networks; and \PaperAmazon{} from \href{http://amazon-reviews-2023.github.io}{Amazon Reviews 2023}, user-product review graphs in selected product categories. Table~\ref{tab:datasets} lists $|U|$, $|V|$, and $|E|$ for each graph. All tests were run on a computer with Ubuntu, an Intel(R) Core(TM) Ultra 7 258V CPU, 8 threads, and 32 gigabytes of RAM.

\begin{table*}[t]
\centering
\setlength{\abovecaptionskip}{2pt}
\setlength{\belowcaptionskip}{1pt}
\caption{Size of graphs used in the experiments}
\label{tab:datasets}
\scriptsize
\setlength{\tabcolsep}{3.2pt}
\setlength{\aboverulesep}{0.12ex}
\setlength{\belowrulesep}{0.12ex}
\setlength{\abovetopsep}{0pt}
\setlength{\belowbottomsep}{0pt}
\renewcommand{\arraystretch}{0.9}
\begin{tabular}{@{}lrrr@{\hspace{3.5pt}\vrule width 0.15pt\hspace{3.5pt}}lrrr@{\hspace{3.5pt}\vrule width 0.15pt\hspace{3.5pt}}lrrr@{}}
    \toprule
    Graph & $|U|$ & $|V|$ & $|E|$ & Graph & $|U|$ & $|V|$ & $|E|$ & Graph & $|U|$ & $|V|$ & $|E|$ \\
    \midrule
    Appliances & 104,237 & 1,755,732 & 2,128,628 & Edit Rowikibooks & 443 & 4,221 & 18,549 & Magazine & 3,391 & 60,144 & 71,520 \\
    Beauty & 115,709 & 631,986 & 701,551 & Edit Srwikiquote & 402 & 1,823 & 8,695 & Matter & 16,726 & 22,015 & 58,618 \\
    Bitcoin & 3,286 & 3,754 & 24,209 & Edit Vewiki & 543 & 1,532 & 11,069 & Moreno & 888 & 1,597 & 2,300 \\
    Boxes & 1,128 & 15,237 & 16,239 & Edit Wowiktionary & 193 & 3,646 & 17,800 & Moreno Blogs & 990 & 1,065 & 19,048 \\
    Ciaodvd & 1,438 & 4,299 & 40,156 & Edit Zuwiktionary & 214 & 1,404 & 7,555 & Moreno Health & 2,313 & 2,441 & 12,992 \\
    Dblp Cite & 3,158 & 11,566 & 49,782 & Euroroad & 891 & 1,092 & 1,440 & Music & 70,519 & 100,952 & 130,457 \\
    Dimacs Polblogs & 1,224 & 1,224 & 33,453 & Facebook & 28 & 2,885 & 3,003 & Nawiki & 844 & 4,014 & 70,718 \\
    Dnc Corecipient & 653 & 714 & 12,108 & Fashion & 874,297 & 2,035,490 & 2,500,962 & Openflights & 3,409 & 3,418 & 67,686 \\
    Edit Guwikiquote & 963 & 1,678 & 11,387 & Gift Cards & 1,894 & 132,732 & 152,433 & P2P Gnutella09 & 3,055 & 8,038 & 26,036 \\
    Edit Jamwiki & 177 & 2,741 & 17,669 & Gnutella & 4,935 & 10,856 & 40,017 & Petster Hamster & 1,766 & 2,244 & 16,654 \\
    Edit Mkwikisource & 218 & 6,635 & 13,824 & Health & 62,597 & 461,656 & 494,144 & Pgp Arenas & 5,596 & 9,657 & 24,339 \\
    Edit Mrwiktionary & 281 & 3,995 & 14,375 & Instruments & 259,791 & 1,762,679 & 3,017,462 & Wiki Talk Nds & 605 & 23,094 & 27,455 \\
    Edit Nowikinews & 430 & 4,060 & 16,923 & Maayan Vidal & 1,633 & 2,929 & 6,749 &  &  &  &  \\
    \bottomrule
\end{tabular}
\end{table*}

\FloatBarrier

For each $(k, \theta)$, a $\theta \times \theta$ biclique with $k$ missing edges was injected into the graph before reduction. This ensured that a valid solution was present in each graph. To measure the deviation of each algorithm from the optimal solution, we use the branch-and-pivot algorithm described by Cui et al.~\cite{cui} to find the provably largest solution. The algorithm only found the best solution for \PaperPivot{} graphs under a $600\text{s}$ timeout.

\section{Results}

We define a win as an instance on which an algorithm returns a $\theta$-feasible solution with more edges than every other heuristic. When two or more $\theta$-feasible solutions have the same number of edges, the one with the smaller wall-clock time wins. When those times are equal and the $\theta$-heuristic is one of the tied solutions, the $\theta$-heuristic wins. A $\theta$-infeasible solution is a loss and is scored as $0$ edges in all metrics below. An instance on which every algorithm is $\theta$-infeasible is omitted from the win rate.

Each algorithm described above guarantees that its solutions have $k$ or fewer missing edges but does not guarantee $\theta$-feasibility. We therefore report $\theta$-feasibility for each algorithm.

\subsection{Comparing the heuristics}

The $\theta$-heuristic, double-greedy, and Mapped Clique each run once. ACO-default uses $A = 100$, $T = 5$, and $R = 5$ on 8 threads. ACO-budget uses $A = 20$, $T = 1$, and $R = 1$ on 8 threads, as this was the probed budget whose median wall-clock time was closest to Mapped Clique while still matching Mapped Clique's edge count. The reported ACO solution is the best $\theta$-feasible replicate. Its time is the sum of the replicates.

The ratio to the best known solution on an instance is
\[
r_A(I) = \frac{\max_B |E_B(I)|}{|E_A(I)|},
\]
and a $\theta$-infeasible solution has $r_A(I) = \infty$.

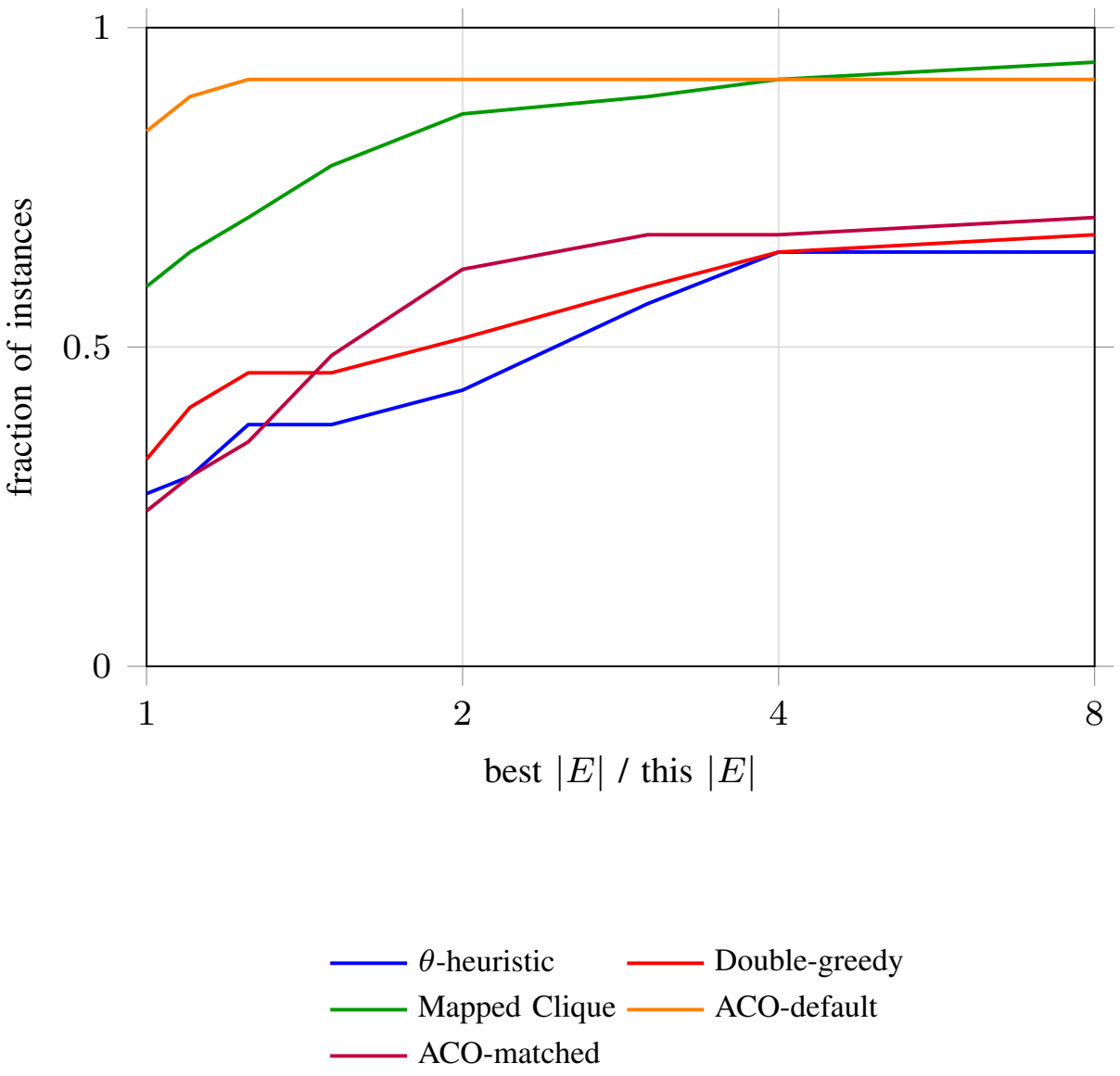
\begin{figure}[!t]
  \centering
  \resizebox{\linewidth}{!}{%
  \begin{tikzpicture}
  \begin{axis}[
    scale only axis,
    width=0.92\columnwidth,
    height=0.62\columnwidth,
    xmode=log,
    log ticks with fixed point,
    xlabel={best $|E|$ / this $|E|$},
    ylabel={fraction of instances},
    xmin=1,
    xmax=8,
    ymin=0,
    ymax=1,
    ytick={0,0.5,1},
    xtick={1,2,4,8},
    tick label style={font=\footnotesize},
    label style={font=\footnotesize},
    legend style={font=\scriptsize, at={(0.5,-0.42)}, anchor=north,
      legend columns=2, legend cell align=left,
      fill=white, draw=none, inner sep=1pt},
    clip=false,
    legend image post style={sharp plot},
    grid=major,
    grid style={gray!25},
    tick align=outside,
  ]
  \addplot[blue, thick] coordinates {(1,0.2703) (1.1,0.2973) (1.25,0.3784) (1.5,0.3784) (2,0.4324) (3,0.5676) (4,0.6486) (8,0.6486)};
  \addlegendentry{$\theta$-heuristic}
  \addplot[red, thick] coordinates {(1,0.3243) (1.1,0.4054) (1.25,0.4595) (1.5,0.4595) (2,0.5135) (3,0.5946) (4,0.6486) (8,0.6757)};
  \addlegendentry{Double-greedy}
  \addplot[green!60!black, thick] coordinates {(1,0.5946) (1.1,0.6486) (1.25,0.7027) (1.5,0.7838) (2,0.8649) (3,0.8919) (4,0.9189) (8,0.9459)};
  \addlegendentry{Mapped Clique}
  \addplot[orange, thick] coordinates {(1,0.8378) (1.1,0.8919) (1.25,0.9189) (1.5,0.9189) (2,0.9189) (3,0.9189) (4,0.9189) (8,0.9189)};
  \addlegendentry{ACO-default}
  \addplot[purple, thick] coordinates {(1,0.2432) (1.1,0.2973) (1.25,0.3514) (1.5,0.4865) (2,0.6216) (3,0.6757) (4,0.6757) (8,0.7027)};
  \addlegendentry{ACO-matched}
  \end{axis}
  \end{tikzpicture}%
  }
  \caption{Dolan–Moré performance profile of solution quality.}
  \label{fig:performance-profile}
\end{figure}

Table~\ref{tab:metrics} also reports the fraction of instances on which each algorithm is $\theta$-feasible, and the mean optimality gap $(E^\star - |E_A|)/E^\star$ on the \PaperPivot{} graphs where branch-and-pivot finished under a $600\text{s}$ timeout. Figure~\ref{fig:performance-profile} is a Dolan-More~\cite{dolan2002} plot of solution quality. It shows the percent of graphs for which an algorithm returned a solution within a factor of $X$ of the best edge count.

\begin{table}[!t]
  \centering
  \caption{Solution quality and runtime of different algorithms at $k = 2$, $\theta = 5$}
  \label{tab:metrics}
  \footnotesize
  \setlength{\tabcolsep}{4pt}
  \begin{tabular}{@{}lrrrrr@{}}
    \toprule
    Algorithm & Win (\%) & Feas. (\%) & Gap (\%) & $t$ (s) \\
    \midrule
    $\theta$-heuristic & 28 & 65 & 57 & 0.0008 \\
    Double-greedy & 6 & 68 & 50 & 0.0033 \\
    Mapped Clique & 33 & 95 & 27 & 0.0071 \\
    ACO-default & 28 & 92 & 2 & 0.433 \\
    ACO-matched & 6 & 70 & 39 & 0.0075 \\
    \bottomrule
  \end{tabular}
\end{table}

\label{table:metrics}

\subsection{Examining ACO}
\label{sec:aco-variations}

\subsubsection{ACO Variations}

We examine different variations of ACO and their effect on solution quality and runtime.

\begin{center}
 \footnotesize
 \setlength{\tabcolsep}{4pt}
 \begin{tabular}{@{}lrrr@{}}
     \toprule
     Variant & Median $|E|$ & Feas. (\%) & Time \\
     \midrule
     None & 23 & 54 & 0.16 \\
     $F_N$ & 63 & 86 & 0.12 \\
     \midrule
     Every ant & 63 & 86 & 0.12 \\
No pheromone & 62 & 92 & 0.09 \\
Best-only & 76 & 95 & 0.11 \\
Greedy fill & 79 & 95 & 0.17 \\
GA~\cite{shah2020} & 34 & 65 & 0.48 \\

     \bottomrule
 \end{tabular}
\end{center}

For median edge count, the table scores $\theta$-infeasible solutions scored as $0$. Restricting candidate selection to neighbors of the most recently visited vertex ($F_N$) results in increased edge count and reduced runtime. Among variants using $F_N$, allowing only the best ant each epoch to deposit pheromone yields better solution quality than allowing every ant or no ants to deposit pheromone. Greedy fill on ant solutions, as well as running greedy fill before determining the best ant on which to deposit pheromone, further increases the median edge count at the cost of increased runtime. Because of this, remaining tests use best-only pheromone deposit and $F_N$ but no greedy fill.

\subsection{Variations in \texorpdfstring{$k$}{k} and \texorpdfstring{$\theta$}{θ}}

We repeat the 100-ant comparison for $k \in \{1,2,3,4\}$ at $\theta = 5$ and for $\theta \in \{5, 6, 7, 8\}$ at $k = 3$.

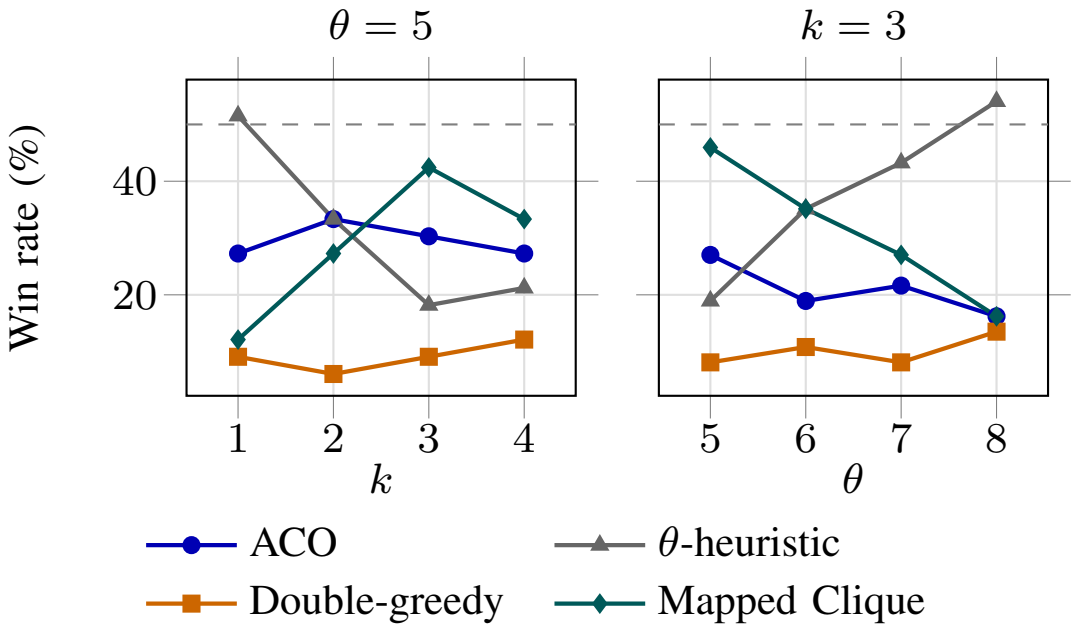
\begin{center}
\begin{tikzpicture}
\begin{groupplot}[
  group style={group size=2 by 1,
    horizontal sep=0.55cm},
  scale only axis,
  width=0.32\columnwidth,
  height=0.26\columnwidth,
  tick label style={font=\footnotesize, inner sep=1pt},
  label style={font=\footnotesize, inner sep=1pt},
  title style={font=\footnotesize, inner sep=1.5pt},
  xlabel style={align=center},
  grid=major,
  grid style={gray!25},
  tick align=outside,
  ymin=2.2211,
  ymax=57.8935,
  ytick={20,40},
]
\nextgroupplot[
  xlabel={$k$},
  title={$\theta = 5$},
  xmin=0.46,
  xmax=4.54,
  xtick={1,2,3,4},
  legend to name=sweepWin,
  legend columns=2,
  legend cell align=left,
  legend style={
    draw=none, fill=none, font=\footnotesize,
    inner sep=1pt,
    /tikz/every even column/.append style={column sep=0.7em}},
]
\addplot[solid, thick, mark={*}, mark size=1.3pt, color={blue!70!black}] coordinates {(1,27.2727) (2,33.3333) (3,30.3030) (4,27.2727)};
\addlegendentry{ACO}
\addplot[solid, thick, mark={triangle*}, mark size=1.3pt, color={black!60}] coordinates {(1,51.5152) (2,33.3333) (3,18.1818) (4,21.2121)};
\addlegendentry{$\theta$-heuristic}
\addplot[solid, thick, mark={square*}, mark size=1.3pt, color={orange!80!black}] coordinates {(1,9.0909) (2,6.0606) (3,9.0909) (4,12.1212)};
\addlegendentry{Double-greedy}
\addplot[solid, thick, mark={diamond*}, mark size=1.3pt, color={teal!70!black}] coordinates {(1,12.1212) (2,27.2727) (3,42.4242) (4,33.3333)};
\addlegendentry{Mapped Clique}
\draw[dashed, gray] (axis cs:0.46,50) -- (axis cs:4.54,50);
\nextgroupplot[
  xlabel={$\theta$},
  title={$k = 3$},
  xmin=4.46,
  xmax=8.54,
  xtick={5,6,7,8},
  yticklabels={},
]
\addplot[solid, thick, mark={*}, mark size=1.3pt, color={blue!70!black}] coordinates {(5,27.0270) (6,18.9189) (7,21.6216) (8,16.2162)};
\addplot[solid, thick, mark={triangle*}, mark size=1.3pt, color={black!60}] coordinates {(5,18.9189) (6,35.1351) (7,43.2432) (8,54.0541)};
\addplot[solid, thick, mark={square*}, mark size=1.3pt, color={orange!80!black}] coordinates {(5,8.1081) (6,10.8108) (7,8.1081) (8,13.5135)};
\addplot[solid, thick, mark={diamond*}, mark size=1.3pt, color={teal!70!black}] coordinates {(5,45.9459) (6,35.1351) (7,27.0270) (8,16.2162)};
\draw[dashed, gray] (axis cs:4.46,50) -- (axis cs:8.54,50);
\end{groupplot}
\path (group c1r1.west)
  node[xshift=-30pt, rotate=90, anchor=center,
       font=\footnotesize, inner sep=0pt]
  {Win rate (\%)};
\node[anchor=north, inner sep=0pt]
  at ([yshift=-2pt]current bounding box.south)
  {\pgfplotslegendfromname{sweepWin}};
\end{tikzpicture}
\end{center}

\begin{figure}[!t]
  \centering
  \begin{tikzpicture}
  \begin{groupplot}[
    group style={group size=2 by 2,
      horizontal sep=1.5cm, vertical sep=1.48cm},
    scale only axis,
    width=0.28\columnwidth,
    height=0.22\columnwidth,
    ymode=log,
    grid=major,
    major grid style={black!22, thin},
    minor tick num=0,
    minor xtick={},
    minor ytick={},
    tick align=outside,
    tick style={black, thin},
    tick label style={font=\scriptsize, inner sep=1pt},
    label style={font=\scriptsize},
    ylabel near ticks,
  ]
\nextgroupplot[
    ylabel={Time (s)},
    ylabel style={font=\scriptsize, inner sep=1pt},
    xlabel={$k$},
    xlabel style={font=\scriptsize, inner sep=1pt},
    xtick={1,2,3,4},
    xmin=0.65,
    xmax=4.35,
    enlarge y limits=0.08,
    legend to name=paramRuntimeK,
    legend columns=2,
    legend cell align=left,
    legend style={
      draw=black!45, fill=white, font=\scriptsize,
      inner sep=3pt, row sep=1pt,
      /tikz/every even column/.append style={column sep=0.85em}},
]
  \addplot[solid, semithick, mark=*, mark size=1.6pt, color={blue!70!black}, mark options={solid, fill={blue!70!black}, draw={blue!70!black}}] coordinates {(1,0.126) (2,0.1365) (3,0.1441) (4,0.1613)};
  \addlegendentry{ACO ($\theta = 8$)}
  \addplot[solid, semithick, mark=triangle*, mark size=1.6pt, color={black!60}, mark options={solid, fill={black!60}, draw={black!60}}] coordinates {(1,0.0022) (2,0.0023) (3,0.0031) (4,0.0025)};
  \addlegendentry{$\theta$-heuristic ($\theta = 8$)}
  \addplot[solid, semithick, mark=square*, mark size=1.6pt, color={orange!80!black}, mark options={solid, fill={orange!80!black}, draw={orange!80!black}}] coordinates {(1,0.009) (2,0.0095) (3,0.0108) (4,0.0128)};
  \addlegendentry{Double-greedy ($\theta = 8$)}
  \addplot[solid, semithick, mark=diamond*, mark size=1.6pt, color={teal!70!black}, mark options={solid, fill={teal!70!black}, draw={teal!70!black}}] coordinates {(1,0.115) (2,0.1053) (3,0.0834) (4,0.1)};
  \addlegendentry{Mapped Clique ($\theta = 8$)}
\nextgroupplot[
    xlabel={$k$},
    xlabel style={font=\scriptsize, inner sep=1pt},
    xtick={1,2,3,4},
    xmin=0.65,
    xmax=4.35,
    enlarge y limits=0.08,
]
  \addplot[solid, semithick, mark=*, mark size=1.6pt, color={blue!70!black}, mark options={solid, fill={blue!70!black}, draw={blue!70!black}}] coordinates {(1,0.129) (2,0.1451) (3,0.197) (4,0.1715)};
  \addplot[solid, semithick, mark=triangle*, mark size=1.6pt, color={black!60}, mark options={solid, fill={black!60}, draw={black!60}}] coordinates {(1,0.0056) (2,0.0097) (3,0.0068) (4,0.0053)};
  \addplot[solid, semithick, mark=square*, mark size=1.6pt, color={orange!80!black}, mark options={solid, fill={orange!80!black}, draw={orange!80!black}}] coordinates {(1,0.0255) (2,0.0268) (3,0.0422) (4,0.0513)};
  \addplot[solid, semithick, mark=diamond*, mark size=1.6pt, color={teal!70!black}, mark options={solid, fill={teal!70!black}, draw={teal!70!black}}] coordinates {(1,0.9073) (2,0.666) (3,0.4308) (4,0.6065)};
\nextgroupplot[
    ylabel={Time (s)},
    ylabel style={font=\scriptsize, inner sep=1pt},
    xlabel={$k$},
    xlabel style={font=\scriptsize, inner sep=1pt},
    xtick={1,2,3,4},
    xmin=0.65,
    xmax=4.35,
    enlarge y limits=0.08,
]
  \addplot[solid, semithick, mark=*, mark size=1.6pt, color={blue!70!black}, mark options={solid, fill={blue!70!black}, draw={blue!70!black}}] coordinates {(1,0.9599) (2,0.9225) (3,0.9209) (4,0.822)};
  \addplot[solid, semithick, mark=triangle*, mark size=1.6pt, color={black!60}, mark options={solid, fill={black!60}, draw={black!60}}] coordinates {(1,0.0049) (2,0.0056) (3,0.0054) (4,0.0058)};
  \addplot[solid, semithick, mark=square*, mark size=1.6pt, color={orange!80!black}, mark options={solid, fill={orange!80!black}, draw={orange!80!black}}] coordinates {(1,0.0267) (2,0.0315) (3,0.0312) (4,0.0347)};
  \addplot[solid, semithick, mark=diamond*, mark size=1.6pt, color={teal!70!black}, mark options={solid, fill={teal!70!black}, draw={teal!70!black}}] coordinates {(1,0.0451) (2,0.0503) (3,0.0473) (4,0.0452)};
\nextgroupplot[
    xlabel={$k$},
    xlabel style={font=\scriptsize, inner sep=1pt},
    xtick={1,2,3,4},
    xmin=0.65,
    xmax=4.35,
    enlarge y limits=0.08,
]
  \addplot[solid, semithick, mark=*, mark size=1.6pt, color={blue!70!black}, mark options={solid, fill={blue!70!black}, draw={blue!70!black}}] coordinates {(1,0.0139) (2,0.0157) (3,0.0255) (4,0.0331)};
  \addplot[solid, semithick, mark=triangle*, mark size=1.6pt, color={black!60}, mark options={solid, fill={black!60}, draw={black!60}}] coordinates {(1,0.0001) (2,0.0001) (3,0.0002) (4,0.0004)};
  \addplot[solid, semithick, mark=square*, mark size=1.6pt, color={orange!80!black}, mark options={solid, fill={orange!80!black}, draw={orange!80!black}}] coordinates {(1,0.0001) (2,0.0002) (3,0.0006) (4,0.0009)};
  \addplot[solid, semithick, mark=diamond*, mark size=1.6pt, color={teal!70!black}, mark options={solid, fill={teal!70!black}, draw={teal!70!black}}] coordinates {(1,0.0003) (2,0.0004) (3,0.0011) (4,0.0025)};
  \end{groupplot}
  \node[anchor=north, font=\scriptsize, inner sep=0pt, align=center] at ([yshift=-26pt]group c1r1.south) {(a) Dnc Corecipient};
  \node[anchor=north, font=\scriptsize, inner sep=0pt, align=center] at ([yshift=-26pt]group c2r1.south) {(b) Dimacs Polblogs};
  \node[anchor=north, font=\scriptsize, inner sep=0pt, align=center] at ([yshift=-26pt]group c1r2.south) {(c) Nawiki};
  \node[anchor=north, font=\scriptsize, inner sep=0pt, align=center] at ([yshift=-26pt]group c2r2.south) {(d) Gnutella};
  \node[anchor=north, inner sep=0pt] at ([yshift=-3pt]current bounding box.south) {\pgfplotslegendfromname{paramRuntimeK}};
  \end{tikzpicture}
  \par\vspace{0.35em}
  \begin{tikzpicture}
  \begin{groupplot}[
    group style={group size=2 by 2,
      horizontal sep=1.5cm, vertical sep=1.48cm},
    scale only axis,
    width=0.28\columnwidth,
    height=0.22\columnwidth,
    ymode=log,
    grid=major,
    major grid style={black!22, thin},
    minor tick num=0,
    minor xtick={},
    minor ytick={},
    tick align=outside,
    tick style={black, thin},
    tick label style={font=\scriptsize, inner sep=1pt},
    label style={font=\scriptsize},
    ylabel near ticks,
  ]
\nextgroupplot[
    ylabel={Time (s)},
    ylabel style={font=\scriptsize, inner sep=1pt},
    xlabel={$\theta$},
    xlabel style={font=\scriptsize, inner sep=1pt},
    xtick={5,6,7,8},
    xmin=4.65,
    xmax=8.35,
    enlarge y limits=0.08,
    legend to name=paramRuntimeTheta,
    legend columns=2,
    legend cell align=left,
    legend style={
      draw=black!45, fill=white, font=\scriptsize,
      inner sep=3pt, row sep=1pt,
      /tikz/every even column/.append style={column sep=0.85em}},
]
  \addplot[solid, semithick, mark=*, mark size=1.6pt, color={blue!70!black}, mark options={solid, fill={blue!70!black}, draw={blue!70!black}}] coordinates {(5,0.1349) (6,0.0921) (7,0.1179) (8,0.1441)};
  \addlegendentry{ACO ($k = 3$)}
  \addplot[solid, semithick, mark=triangle*, mark size=1.6pt, color={black!60}, mark options={solid, fill={black!60}, draw={black!60}}] coordinates {(5,0.0018) (6,0.002) (7,0.0024) (8,0.0031)};
  \addlegendentry{$\theta$-heuristic ($k = 3$)}
  \addplot[solid, semithick, mark=square*, mark size=1.6pt, color={orange!80!black}, mark options={solid, fill={orange!80!black}, draw={orange!80!black}}] coordinates {(5,0.0117) (6,0.0113) (7,0.0116) (8,0.0108)};
  \addlegendentry{Double-greedy ($k = 3$)}
  \addplot[solid, semithick, mark=diamond*, mark size=1.6pt, color={teal!70!black}, mark options={solid, fill={teal!70!black}, draw={teal!70!black}}] coordinates {(5,0.16) (6,0.1322) (7,0.1074) (8,0.0834)};
  \addlegendentry{Mapped Clique ($k = 3$)}
\nextgroupplot[
    xlabel={$\theta$},
    xlabel style={font=\scriptsize, inner sep=1pt},
    xtick={5,6,7,8},
    xmin=4.65,
    xmax=8.35,
    enlarge y limits=0.08,
]
  \addplot[solid, semithick, mark=*, mark size=1.6pt, color={blue!70!black}, mark options={solid, fill={blue!70!black}, draw={blue!70!black}}] coordinates {(5,0.1538) (6,0.1381) (7,0.1317) (8,0.197)};
  \addplot[solid, semithick, mark=triangle*, mark size=1.6pt, color={black!60}, mark options={solid, fill={black!60}, draw={black!60}}] coordinates {(5,0.0049) (6,0.005) (7,0.005) (8,0.0068)};
  \addplot[solid, semithick, mark=square*, mark size=1.6pt, color={orange!80!black}, mark options={solid, fill={orange!80!black}, draw={orange!80!black}}] coordinates {(5,0.0489) (6,0.0472) (7,0.0495) (8,0.0422)};
  \addplot[solid, semithick, mark=diamond*, mark size=1.6pt, color={teal!70!black}, mark options={solid, fill={teal!70!black}, draw={teal!70!black}}] coordinates {(5,1.353) (6,0.9959) (7,0.6362) (8,0.4308)};
\nextgroupplot[
    ylabel={Time (s)},
    ylabel style={font=\scriptsize, inner sep=1pt},
    xlabel={$\theta$},
    xlabel style={font=\scriptsize, inner sep=1pt},
    xtick={5,6,7,8},
    xmin=4.65,
    xmax=8.35,
    enlarge y limits=0.08,
]
  \addplot[solid, semithick, mark=*, mark size=1.6pt, color={blue!70!black}, mark options={solid, fill={blue!70!black}, draw={blue!70!black}}] coordinates {(5,0.8184) (6,0.6566) (7,0.7541) (8,0.9209)};
  \addplot[solid, semithick, mark=triangle*, mark size=1.6pt, color={black!60}, mark options={solid, fill={black!60}, draw={black!60}}] coordinates {(5,0.0044) (6,0.0051) (7,0.0052) (8,0.0054)};
  \addplot[solid, semithick, mark=square*, mark size=1.6pt, color={orange!80!black}, mark options={solid, fill={orange!80!black}, draw={orange!80!black}}] coordinates {(5,0.057) (6,0.0374) (7,0.0322) (8,0.0312)};
  \addplot[solid, semithick, mark=diamond*, mark size=1.6pt, color={teal!70!black}, mark options={solid, fill={teal!70!black}, draw={teal!70!black}}] coordinates {(5,0.0597) (6,0.0478) (7,0.0462) (8,0.0473)};
\nextgroupplot[
    xlabel={$\theta$},
    xlabel style={font=\scriptsize, inner sep=1pt},
    xtick={5,6,7,8},
    xmin=4.65,
    xmax=8.35,
    enlarge y limits=0.08,
]
  \addplot[solid, semithick, mark=*, mark size=1.6pt, color={blue!70!black}, mark options={solid, fill={blue!70!black}, draw={blue!70!black}}] coordinates {(5,0.1715) (6,0.0313) (7,0.0221) (8,0.0255)};
  \addplot[solid, semithick, mark=triangle*, mark size=1.6pt, color={black!60}, mark options={solid, fill={black!60}, draw={black!60}}] coordinates {(5,0.0018) (6,0.0004) (7,0.0003) (8,0.0002)};
  \addplot[solid, semithick, mark=square*, mark size=1.6pt, color={orange!80!black}, mark options={solid, fill={orange!80!black}, draw={orange!80!black}}] coordinates {(5,0.0129) (6,0.0014) (7,0.0009) (8,0.0006)};
  \addplot[solid, semithick, mark=diamond*, mark size=1.6pt, color={teal!70!black}, mark options={solid, fill={teal!70!black}, draw={teal!70!black}}] coordinates {(5,0.0193) (6,0.0075) (7,0.0039) (8,0.0011)};
  \end{groupplot}
  \node[anchor=north, font=\scriptsize, inner sep=0pt, align=center] at ([yshift=-26pt]group c1r1.south) {(a) Dnc Corecipient};
  \node[anchor=north, font=\scriptsize, inner sep=0pt, align=center] at ([yshift=-26pt]group c2r1.south) {(b) Dimacs Polblogs};
  \node[anchor=north, font=\scriptsize, inner sep=0pt, align=center] at ([yshift=-26pt]group c1r2.south) {(c) Nawiki};
  \node[anchor=north, font=\scriptsize, inner sep=0pt, align=center] at ([yshift=-26pt]group c2r2.south) {(d) Gnutella};
  \node[anchor=north, inner sep=0pt] at ([yshift=-3pt]current bounding box.south) {\pgfplotslegendfromname{paramRuntimeTheta}};
  \end{tikzpicture}
  \caption{Discovery time versus $k$ and $\theta$.}
  \label{fig:param-runtime}
\end{figure}
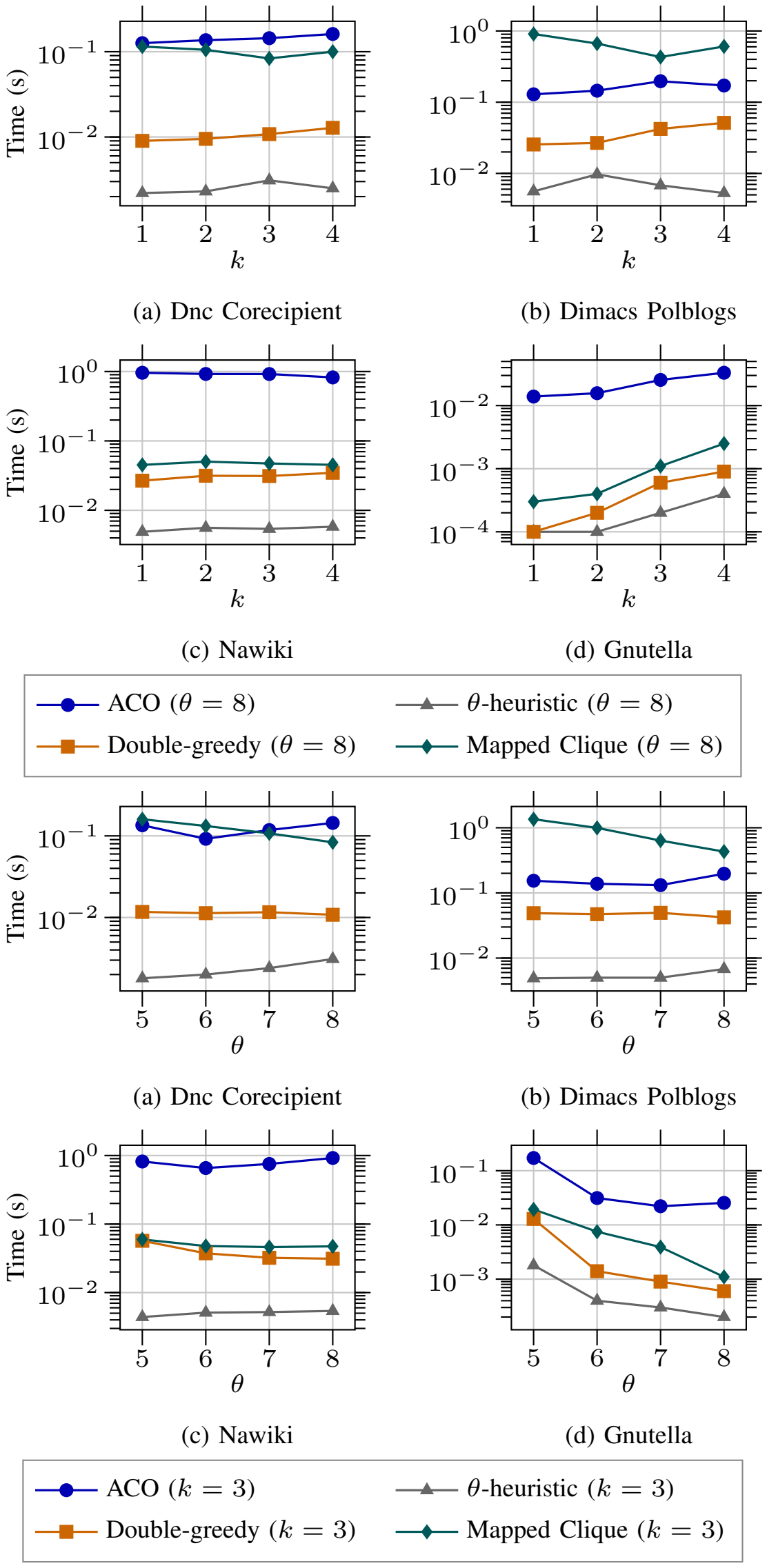

ACO is consistently the slowest algorithm, followed by Mapped Clique, double-greedy, and the $\theta$-heuristic being the fastest (Figure~\ref{fig:param-runtime}).

\begin{table*}[t]
\centering
\setlength{\abovecaptionskip}{1pt}
\setlength{\belowcaptionskip}{0pt}
\caption{Each algorithm's performance on different $(k, \theta)$}
\label{tab:method-summary}
\scriptsize
\setlength{\tabcolsep}{2.2pt}
\setlength{\aboverulesep}{0.12ex}
\setlength{\belowrulesep}{0.12ex}
\setlength{\cmidrulesep}{0pt}
\renewcommand{\arraystretch}{0.9}
\begin{tabular}{@{}rr rrrr rrrr rrrr rrrr@{}}
\toprule
&& \multicolumn{4}{c}{$\theta$-heuristic}& \multicolumn{4}{c}{ACO}& \multicolumn{4}{c}{Double-greedy}& \multicolumn{4}{c}{Mapped Clique} \\
\cmidrule(lr){3-6}\cmidrule(lr){7-10}\cmidrule(lr){11-14}\cmidrule(lr){15-18}
$k$ & $\theta$& Win (\%) & $|E|$ & Feas. (\%) & $t$& Win (\%) & $|E|$ & Feas. (\%) & $t$& Win (\%) & $|E|$ & Feas. (\%) & $t$& Win (\%) & $|E|$ & Feas. (\%) & $t$ \\
\midrule
1 & 5 & \textbf{50.0} & 32 & 84.2 & \textbf{0.0009} & 26.3 & \textbf{71} & \textbf{100.0} & 0.254 & 7.9 & 57 & 92.1 & 0.0014 & 15.8 & 41.5 & \textbf{100.0} & 0.0063 \\
1 & 8 & \textbf{57.9} & \textbf{63} & 84.2 & \textbf{0.0000} & 26.3 & \textbf{63} & 94.7 & 0.071 & 2.6 & \textbf{63} & 84.2 & 0.0001 & 13.2 & \textbf{63} & \textbf{100.0} & 0.0009 \\
2 & 5 & 29.7 & 29.5 & 68.4 & \textbf{0.0005} & \textbf{32.4} & \textbf{73} & \textbf{94.7} & 0.293 & 5.4 & 35.5 & 68.4 & 0.0032 & \textbf{32.4} & 43.5 & \textbf{94.7} & 0.011 \\
2 & 8 & \textbf{65.8} & \textbf{62} & 89.5 & \textbf{0.0001} & 23.7 & \textbf{62} & 92.1 & 0.093 & 2.6 & \textbf{62} & 89.5 & 0.0002 & 7.9 & \textbf{62} & \textbf{94.7} & 0.0027 \\
3 & 5 & 18.4 & 22 & 52.6 & \textbf{0.0018} & 31.6 & \textbf{69.5} & 92.1 & 1.08 & 5.3 & 29.5 & 55.3 & 0.015 & \textbf{44.7} & 52 & \textbf{100.0} & 0.025 \\
3 & 6 & 34.2 & 33.5 & 65.8 & \textbf{0.0008} & 18.4 & \textbf{45} & 92.1 & 0.355 & 10.5 & 39 & 63.2 & 0.0031 & \textbf{36.8} & \textbf{45} & \textbf{94.7} & 0.0072 \\
3 & 7 & \textbf{44.7} & 46 & 71.1 & \textbf{0.0005} & 23.7 & 46 & 94.7 & 0.176 & 5.3 & 46 & 76.3 & 0.0014 & 26.3 & \textbf{49.5} & \textbf{97.4} & 0.0053 \\
3 & 8 & \textbf{50.0} & \textbf{61} & 86.8 & \textbf{0.0003} & 28.9 & \textbf{61} & \textbf{92.1} & 0.134 & 10.5 & \textbf{61} & 84.2 & 0.0004 & 10.5 & \textbf{61} & 89.5 & 0.0026 \\
4 & 5 & 22.9 & 21 & 55.3 & \textbf{0.0034} & 28.6 & \textbf{77.5} & 71.1 & 2.55 & 8.6 & 23.5 & 55.3 & 0.084 & \textbf{40.0} & 51 & \textbf{89.5} & 0.264 \\
4 & 8 & \textbf{39.5} & \textbf{60} & 65.8 & \textbf{0.0005} & 23.7 & \textbf{60} & 86.8 & 0.288 & 10.5 & \textbf{60} & 68.4 & 0.0014 & 26.3 & \textbf{60} & \textbf{92.1} & 0.0052 \\
\bottomrule
\end{tabular}
\end{table*}

Table~\ref{tab:method-summary} reports each algorithm's performance on different $(k, \theta)$. Table~\ref{tab:heuristics-versus} reports, for each $(k, \theta)$, the share of graphs on which a method has is better, worse, or tied with the $\theta$-heuristic, purely by edge count. Table~\ref{tab:heuristics-theta-k} pools graphs by $\theta - k$. The upper block is each method's win rate against the other methods. The lower block is the share of the same graphs on which each method beats the $\theta$-heuristic. Table~\ref{tab:heuristics-log-edges} shows the win rates of algorithms on different graph sizes, where $|E'|$ is the edge count after reduction. Table~\ref{tab:heuristics-best-edges} reports the percent of graphs on which each method uniquely has the most edges, in the same $|E'|$ bins.

\begin{table*}[t]
\centering
\setlength{\abovecaptionskip}{1pt}
\setlength{\belowcaptionskip}{0pt}
\caption{Edge count against the $\theta$-heuristic. Better, Tie, and Worse are $|E| > |E_\theta|$, $|E| = |E_\theta|$, and $|E| < |E_\theta|$.}
\label{tab:heuristics-versus}
\scriptsize
\setlength{\tabcolsep}{2.2pt}
\setlength{\aboverulesep}{0.12ex}
\setlength{\belowrulesep}{0.12ex}
\setlength{\cmidrulesep}{0pt}
\renewcommand{\arraystretch}{0.9}
\begin{tabular}{@{}rr rrrr rrrr rrrr@{}}
\toprule
&& \multicolumn{4}{c}{ACO}& \multicolumn{4}{c}{Double-greedy}& \multicolumn{4}{c}{Mapped Clique} \\
\cmidrule(lr){3-6}\cmidrule(lr){7-10}\cmidrule(lr){11-14}
$k$ & $\theta$& $n$ & Better & Tie & Worse& $n$ & Better & Tie & Worse& $n$ & Better & Tie & Worse \\
\midrule
1 & 5 & 38 & 50.0 & 47.4 & 2.6 & 38 & 15.8 & 78.9 & 5.3 & 38 & 39.5 & 44.7 & 15.8 \\
1 & 8 & 38 & 39.5 & 52.6 & 7.9 & 38 & 7.9 & 86.8 & 5.3 & 38 & 31.6 & 57.9 & 10.5 \\
2 & 5 & 38 & 60.5 & 31.6 & 7.9 & 38 & 13.2 & 81.6 & 5.3 & 38 & 60.5 & 28.9 & 10.5 \\
2 & 8 & 38 & 34.2 & 52.6 & 13.2 & 38 & 7.9 & 78.9 & 13.2 & 38 & 23.7 & 60.5 & 15.8 \\
3 & 5 & 38 & 73.7 & 18.4 & 7.9 & 38 & 13.2 & 81.6 & 5.3 & 38 & 76.3 & 15.8 & 7.9 \\
3 & 6 & 38 & 55.3 & 31.6 & 13.2 & 38 & 21.1 & 71.1 & 7.9 & 38 & 63.2 & 28.9 & 7.9 \\
3 & 7 & 38 & 47.4 & 47.4 & 5.3 & 38 & 15.8 & 78.9 & 5.3 & 38 & 44.7 & 39.5 & 15.8 \\
3 & 8 & 38 & 42.1 & 47.4 & 10.5 & 38 & 13.2 & 78.9 & 7.9 & 38 & 26.3 & 50.0 & 23.7 \\
4 & 5 & 38 & 55.3 & 31.6 & 13.2 & 38 & 13.2 & 78.9 & 7.9 & 38 & 63.2 & 23.7 & 13.2 \\
4 & 8 & 38 & 44.7 & 42.1 & 13.2 & 38 & 13.2 & 78.9 & 7.9 & 38 & 39.5 & 39.5 & 21.1 \\
\midrule
\textbf{All} &  & 380 & 50.3 & 40.3 & 9.5 & 380 & 13.4 & 79.5 & 7.1 & 380 & 46.8 & 38.9 & 14.2 \\
\bottomrule
\end{tabular}
\end{table*}

\begin{table}[t]
\centering
\setlength{\abovecaptionskip}{1pt}
\setlength{\belowcaptionskip}{0pt}
\caption{Win rate (\%) by $\theta - k$. Below, the rate against the $\theta$-heuristic.}
\label{tab:heuristics-theta-k}
\scriptsize
\setlength{\tabcolsep}{3pt}
\setlength{\aboverulesep}{0.12ex}
\setlength{\belowrulesep}{0.12ex}
\setlength{\cmidrulesep}{0pt}
\renewcommand{\arraystretch}{0.9}
\begin{tabular}{@{}l r r r r r r r@{}}
\toprule
& \multicolumn{7}{c}{$\theta - k$} \\
\cmidrule(lr){2-8}
& 1 & 2 & 3 & 4 & 5 & 6 & 7 \\
\midrule
$\theta$-heuristic & 22.9 & 18.4 & 32.0 & \textbf{44.7} & \textbf{50.0} & \textbf{65.8} & \textbf{57.9} \\
ACO & 28.6 & 31.6 & 25.3 & 24.6 & 28.9 & 23.7 & 26.3 \\
Double-greedy & 8.6 & 5.3 & 8.0 & 7.9 & 10.5 & 2.6 & 2.6 \\
Mapped Clique & \textbf{40.0} & \textbf{44.7} & \textbf{34.7} & 22.8 & 10.5 & 7.9 & 13.2 \\
\midrule
$n$ & 35 & 38 & 75 & 114 & 38 & 38 & 38 \\
\midrule
& \multicolumn{7}{c}{vs.\ $\theta$-heuristic} \\
\cmidrule(lr){2-8}
& 1 & 2 & 3 & 4 & 5 & 6 & 7 \\
\midrule
ACO & 60.0 & 73.7 & 58.7 & \textbf{47.4} & \textbf{42.1} & \textbf{34.2} & \textbf{39.5} \\
Double-greedy & 14.3 & 15.8 & 17.3 & 16.7 & 15.8 & 7.9 & 7.9 \\
Mapped Clique & \textbf{68.6} & \textbf{76.3} & \textbf{62.7} & 41.2 & 26.3 & 23.7 & 31.6 \\
\bottomrule
\end{tabular}
\end{table}

\begin{table}[t]
\centering
\setlength{\abovecaptionskip}{1pt}
\setlength{\belowcaptionskip}{0pt}
\caption{Win rate (\%) by $\log_{10}|E'|$. Below, the rate against the $\theta$-heuristic.}
\label{tab:heuristics-log-edges}
\scriptsize
\setlength{\tabcolsep}{3pt}
\setlength{\aboverulesep}{0.12ex}
\setlength{\belowrulesep}{0.12ex}
\setlength{\cmidrulesep}{0pt}
\renewcommand{\arraystretch}{0.9}
\begin{tabular}{@{}l r r r r r r@{}}
\toprule
& \multicolumn{6}{c}{$\lfloor\log_{10}|E'|\rfloor$} \\
\cmidrule(lr){2-7}
& $[1, 2)$ & $[2, 3)$ & $[3, 4)$ & $[4, 5)$ & $[5, 6)$ & $[6, 7)$ \\
\midrule
$\theta$-heuristic & \textbf{91.7} & 14.3 & 29.6 & 23.5 & 16.7 & 0.0 \\
ACO & 0.0 & 10.2 & \textbf{37.6} & \textbf{48.0} & 0.0 & 0.0 \\
Double-greedy & 7.3 & 4.1 & 4.0 & 12.2 & 0.0 & 0.0 \\
Mapped Clique & 1.0 & \textbf{71.4} & 28.8 & 16.3 & \textbf{83.3} & \textbf{100.0} \\
\midrule
$n$ & 96 & 49 & 125 & 98 & 6 & 2 \\
\midrule
& \multicolumn{6}{c}{vs.\ $\theta$-heuristic} \\
\cmidrule(lr){2-7}
& $[1, 2)$ & $[2, 3)$ & $[3, 4)$ & $[4, 5)$ & $[5, 6)$ & $[6, 7)$ \\
\midrule
ACO & 4.2 & 81.6 & \textbf{64.0} & \textbf{67.3} & 16.7 & 0.0 \\
Double-greedy & \textbf{7.3} & 6.1 & 14.4 & 27.6 & 0.0 & 0.0 \\
Mapped Clique & 4.2 & \textbf{83.7} & 52.8 & 61.2 & \textbf{83.3} & \textbf{100.0} \\
\midrule
$n$ & 96 & 49 & 125 & 98 & 6 & 2 \\
\bottomrule
\end{tabular}
\end{table}

\begin{table}[t]
\centering
\setlength{\abovecaptionskip}{1pt}
\setlength{\belowcaptionskip}{0pt}
\caption{Percent of graphs on which each method uniquely has the most edges, by $\lfloor\log_{10}|E'|\rfloor$.}
\label{tab:heuristics-best-edges}
\scriptsize
\setlength{\tabcolsep}{3pt}
\setlength{\aboverulesep}{0.12ex}
\setlength{\belowrulesep}{0.12ex}
\setlength{\cmidrulesep}{0pt}
\renewcommand{\arraystretch}{0.9}
\begin{tabular}{@{}l r r r r r r@{}}
\toprule
& \multicolumn{6}{c}{$\lfloor\log_{10}|E'|\rfloor$} \\
\cmidrule(lr){2-7}
& $[1, 2)$ & $[2, 3)$ & $[3, 4)$ & $[4, 5)$ & $[5, 6)$ & $[6, 7)$ \\
\midrule
$\theta$-heuristic & 0.0 & 0.0 & 0.0 & 3.1 & 0.0 & 0.0 \\
ACO & 0.0 & \textbf{8.2} & \textbf{37.6} & \textbf{48.0} & 0.0 & 0.0 \\
Double-greedy & 0.0 & 0.0 & 0.8 & 7.1 & 0.0 & 0.0 \\
Mapped Clique & 0.0 & 6.1 & 8.0 & 10.2 & \textbf{83.3} & \textbf{100.0} \\
\midrule
$n$ & 96 & 49 & 125 & 98 & 6 & 2 \\
\bottomrule
\end{tabular}
\end{table}

\section{Discussion}

\subsection{Interpretation of Results}

Our proposed algorithms address several limitations of the $\theta$-heuristic. Because the $\theta$-heuristic fixes $|U_S| = \theta$, it cannot return a solution with more than $\theta$ vertices on both sides, while our algorithms can. Mapped Clique has the highest or tied-highest feasibility in \PaperFeasTop{} of \PaperFeasSettings{} $(k,\theta)$ settings (Table IV) and matches or exceeds the $\theta$-heuristic's edge count on \PaperMatchClique{} of instances (Table V). ACO matches or exceeds the $\theta$-heuristic on \PaperMatchAco{} of instances and has the smallest optimality gap (\PaperGapAco{}, Table III), but runs roughly \PaperSlowAco$\times$ slower than Mapped Clique. Double-greedy matches or exceeds the $\theta$-heuristic on \PaperMatchDouble{} of instances, but is strictly better on only \PaperBetterDouble{}, at \PaperSlowDouble$\times$ its runtime.

While the $\theta$-heuristic dominates in pure runtime, it performs poorly on graphs with a low $\theta - k$. At $\theta - k \le \PaperBeatLow$, Mapped Clique and ACO beat it on \PaperBeatLowClique{} and \PaperBeatLowAco{} of instances, respectively, compared with \PaperBeatHighClique{} and \PaperBeatHighAco{} at $\theta - k \ge \PaperBeatHigh$ (Table VI).

We hypothesize this is because, when $\theta - k$ is small, a single vertex $v$ can use all or almost all the missing edge budget, and a wrong vertex can ruin an otherwise promising set of vertices. At small $\theta - k$, it is possible for a vertex $v$ to coincidentally have a $d_S \geq \theta - k$ while not being a good choice for the chosen $U_S$. When $\theta - k$ is larger, and therefore $k \ll \theta$, any $v$ must still have a large $d_S \geq \theta - k$, and therefore a candidate $v$ is more likely to be structurally relevant. Additionally, we awarded ties to the fastest algorithm, but the $\theta$-heuristic does not beat any algorithm strictly in edge count often. Its maximum win rate by pure edge count is \PaperWorseClique{} against Mapped Clique on $(k, \theta) = (\PaperWorseAt)$.

Mapped Clique and ACO are superior to the other on different graphs. Mapped Clique's advantage is largest at small $\theta - k$ and decays quickly. We hypothesize this is because the mapped graph $H$ becomes more sparse as $\theta - k$ rises, leaving little for its edge weights $\omega(uu') = |C(u,u')|$ to discriminate. ACO's advantage decays more slowly, and it overtakes Mapped Clique in overall win rate at $\theta - k = \PaperOvertake$ (\PaperOvertakeAco{} vs.\ \PaperOvertakeClique). Additionally, ACO-matched has a worse win rate, feasibility rate, and optimality gap than Mapped Clique (Table~\ref{table:metrics}), so its advantage likely comes from a larger sampling budget. Double-greedy's advantage does not depend on $\theta - k$ (\PaperDoubleBand{} for $\theta - k \le \PaperDoubleMax$) and is concentrated on larger reduced graphs ($|E'| \in \PaperDoubleBin$, \PaperDoubleLarge), which suggests its underlying edge-greedy selection helps it outperform the $\theta$-heuristic.

\subsection{Practical Recommendations}

For $\theta - k \le \PaperBeatLow$, we recommend Mapped Clique, which has the best cost-quality tradeoff. For $\theta - k \ge \PaperOvertake$ and when runtime permits, ACO is preferable. When $\theta - k \ge \PaperBeatHigh$, ties dominate and the $\theta$-heuristic is usually sufficient.

\subsection{Limitations}

Because the branch-and-pivot algorithm of Cui et al.~\cite{cui} has worst-case running time exponential in the number of vertices, it finished within the 10-minute timeout on only \PaperPivot{} of the graphs (Section~\ref{sec:experiment-description}). We therefore could not validate the heuristics' solution quality against the true optimum on large graphs.

Additionally, we injected bicliques with $\theta$ vertices on both sides into the graphs (Section~\ref{sec:experiment-description}). The $\theta$-heuristic may have performed better with a more realistic biclique of $\gg \theta$ vertices on one side. However, our observations that the proposed algorithms can beat the $\theta$-heuristic on subgraphs with $\gg \theta$ vertices on only one side suggest that they address fundamental weaknesses with the $\theta$-heuristic.

Reduction can also prune more nodes and edges with a higher $\theta - k$, and therefore $|E'|$ is lower with higher $\theta - k$ (Table I). For instance, on $|E'| \in \PaperSmallBin$, all methods tie and the $\theta$-heuristic wins by the tie rule (\PaperSmallWin, Table VII). Indeed, comparing strictly the number of instances in which the $\theta$-heuristic finds more edges than any other algorithm reveals that it is very rarely the best solution quality algorithm. Part of the effect of $\theta - k$ may therefore be an effect of $|E'|$.

\section{Conclusion}
In this paper, we proposed novel reduction techniques and heuristics to find the maximum $k$-defective edge biclique.

Code and full results are available on \url{https://github.com/pooch63/kmdb-heuristics}.

\clearpage
\balance

\bibliographystyle{IEEEtran}
\bibliography{references}

@misc{cui,
  author       = {Cui, D. and Li, R. and Dai, Q. and Qin, H. and Wang, G.},
  title        = {On the Efficient Discovery of Maximum {$K$}-Defective Biclique},
  year         = {2025},
  howpublished = {arXiv:2506.16121},
  note         = {[Online]. Available: \url{https://arxiv.org/abs/2506.16121}}
}

@article{dorigo1996,
  author  = {Dorigo, M. and Maniezzo, V. and Colorni, A.},
  title   = {Ant System: Optimization by a Colony of Cooperating Agents},
  journal = {IEEE Transactions on Systems, Man, and Cybernetics, Part B (Cybernetics)},
  volume  = {26},
  number  = {1},
  pages   = {29--41},
  year    = {1996},
  url     = {https://doi.org/10.1109/3477.484436}
}

@inproceedings{wang2025,
  author    = {Wang, Z. and Chang, L. and Yu, J. X.},
  title     = {Identifying Maximum Defective Bicliques in Large Bipartite Graphs},
  booktitle = {2025 IEEE 41st International Conference on Data Engineering (ICDE)},
  pages     = {3710--3723},
  month     = may,
  year      = {2025},
  url       = {https://doi.org/10.1109/ICDE65448.2025.00277}
}

@article{yu2006,
  author  = {Yu, H. and Paccanaro, A. and Trifonov, V. and Gerstein, M.},
  title   = {Predicting Interactions in Protein Networks by Completing Defective Cliques},
  journal = {Bioinformatics},
  volume  = {22},
  number  = {7},
  pages   = {823--829},
  month   = apr,
  year    = {2006},
  url     = {https://doi.org/10.1093/bioinformatics/btl014}
}

@article{yu2023,
  author  = {Yu, K. and Long, C.},
  title   = {Maximum {$k$}-Biplex Search on Bipartite Graphs: A Symmetric-{BK} Branching Approach},
  journal = {Proceedings of the ACM on Management of Data},
  volume  = {1},
  number  = {1},
  year    = {2023},
  month   = mar,
  note    = {{Art. no.} 49},
  url     = {https://doi.org/10.1145/3588729}
}

@article{shah2020,
  author  = {Shah, Shalin},
  title   = {{GCLIQUE}: An Open Source Genetic Algorithm for the Maximum Clique Problem},
  journal = {TechRxiv},
  year    = {2020},
  month   = aug,
  doi     = {10.36227/techrxiv.12814217.v1},
  url     = {https://doi.org/10.36227/techrxiv.12814217.v1}
}

@article{dolan2002,
  author = {Dolan, Elizabeth D. and Moré, Jorge J.},
  journal = {Mathematical Programming},
  number = {2},
  title = {Benchmarking optimization software with performance profiles},
  volume = {91},
  year = {2002},
  pages={201--213}
}

@inproceedings{ignatov2020,
  title={Mixed Integer Programming for Searching Maximum Quasi-Bicliques},
  author={Ignatov, Dmitry I. and Ivanova, Polina and Zamaletdinova, Albina},
  booktitle={Network Algorithms, Data Mining, and Applications},
  pages={19--35},
  year={2020},
  publisher={Springer},
  series={Lecture Notes in Computer Science},
  note={NET 2018}
}

@article{sim2009,
  title={Mining maximal quasi-bicliques: Novel algorithm and applications in the stock market and protein networks},
  author={Sim, Kelvin and Li, Jinyan and Gopalkrishnan, Vivekanand and Liu, Guimei},
  journal={Statistical Analysis and Data Mining: The ASA Data Science Journal},
  volume={2},
  number={4},
  pages={255--273},
  year={2009},
  doi={10.1002/sam.10051}
}

For each graph on each $(k, \theta)$ setting, we report $|U_S|$, $|V_S|$ and $|E_S|$ of each subgraph $S$, and $t$ is the runtime in seconds.

\begin{table*}[t]
\centering
\setlength{\abovecaptionskip}{1pt}
\setlength{\belowcaptionskip}{0pt}
\caption{$k = 1$, $\theta = 5$}
\label{tab:heuristics-k1t5}
\scriptsize
\setlength{\tabcolsep}{1.6pt}
\setlength{\aboverulesep}{0.12ex}
\setlength{\belowrulesep}{0.12ex}
\setlength{\cmidrulesep}{0pt}
\renewcommand{\arraystretch}{0.9}
\begin{tabular}{@{}l rrrr rrrr rrrr rrrr@{}}
\toprule
& \multicolumn{4}{c}{$\theta$-heuristic}& \multicolumn{4}{c}{ACO}& \multicolumn{4}{c}{Double-greedy}& \multicolumn{4}{c}{Mapped Clique} \\
\cmidrule(lr){2-5}\cmidrule(lr){6-9}\cmidrule(lr){10-13}\cmidrule(lr){14-17}
Graph& $|U|$ & $|V|$ & $|E|$ & $t$& $|U|$ & $|V|$ & $|E|$ & $t$& $|U|$ & $|V|$ & $|E|$ & $t$& $|U|$ & $|V|$ & $|E|$ & $t$ \\
\midrule
euroroad & 5 & 5 & \textbf{24} & 0.0 & 5 & 5 & 24 & 39 & 5 & 5 & 24 & 0.0 & 5 & 5 & 24 & 0.1 \\
moreno & 5 & 5 & \textbf{24} & 0.0 & 5 & 5 & 24 & 36 & 5 & 5 & 24 & 0.0 & 5 & 5 & 24 & 0.1 \\
facebook & 5 & 5 & \textbf{24} & 0.0 & 5 & 5 & 24 & 40 & 5 & 5 & 24 & 0.0 & 5 & 5 & 24 & 0.1 \\
maayan-vidal & 5 & 5 & \textbf{24} & 0.0 & 5 & 5 & 24 & 38 & 5 & 5 & 24 & 0.0 & 5 & 5 & 24 & 0.2 \\
edit-zuwiktionary & 5 & 117 & \textbf{584} & 1.1 & 5 & 117 & 584 & 1880 & 5 & 117 & 584 & 2.0 & 5 & 117 & 584 & 4.1 \\
edit-srwikiquote & 5 & 24 & \textbf{119} & 0.9 & 5 & 24 & 119 & 604 & 5 & 24 & 119 & 1.5 & 5 & 16 & 79 & 3.2 \\
\bottomrule
\end{tabular}
\end{table*}

\begin{table*}[t]
\centering
\setlength{\abovecaptionskip}{1pt}
\setlength{\belowcaptionskip}{0pt}
\caption{$k = 1$, $\theta = 8$}
\label{tab:heuristics-k1t8}
\scriptsize
\setlength{\tabcolsep}{1.6pt}
\setlength{\aboverulesep}{0.12ex}
\setlength{\belowrulesep}{0.12ex}
\setlength{\cmidrulesep}{0pt}
\renewcommand{\arraystretch}{0.9}
\begin{tabular}{@{}l rrrr rrrr rrrr rrrr@{}}
\toprule
& \multicolumn{4}{c}{$\theta$-heuristic}& \multicolumn{4}{c}{ACO}& \multicolumn{4}{c}{Double-greedy}& \multicolumn{4}{c}{Mapped Clique} \\
\cmidrule(lr){2-5}\cmidrule(lr){6-9}\cmidrule(lr){10-13}\cmidrule(lr){14-17}
Graph& $|U|$ & $|V|$ & $|E|$ & $t$& $|U|$ & $|V|$ & $|E|$ & $t$& $|U|$ & $|V|$ & $|E|$ & $t$& $|U|$ & $|V|$ & $|E|$ & $t$ \\
\midrule
euroroad & 8 & 8 & \textbf{63} & 0.0 & 8 & 8 & 63 & 62 & 8 & 8 & 63 & 0.0 & 8 & 8 & 63 & 0.2 \\
moreno & 8 & 8 & \textbf{63} & 0.0 & 8 & 8 & 63 & 60 & 8 & 8 & 63 & 0.0 & 8 & 8 & 63 & 0.2 \\
facebook & 8 & 8 & \textbf{63} & 0.0 & 8 & 8 & 63 & 60 & 8 & 8 & 63 & 0.0 & 8 & 8 & 63 & 0.2 \\
maayan-vidal & 8 & 8 & \textbf{63} & 0.0 & 8 & 8 & 63 & 63 & 8 & 8 & 63 & 0.0 & 8 & 8 & 63 & 0.2 \\
edit-zuwiktionary & 8 & 13 & 103 & 0.3 & 8 & 14 & 111 & 398 & 8 & 13 & 103 & 0.7 & 8 & 14 & \textbf{111} & 1.3 \\
edit-srwikiquote & 8 & 5 & 39 & 0.1 & 8 & 8 & 63 & 76 & 7 & 9 & 62 & 0.1 & 8 & 8 & \textbf{63} & 0.3 \\
\bottomrule
\end{tabular}
\end{table*}

\begin{table*}[t]
\centering
\setlength{\abovecaptionskip}{1pt}
\setlength{\belowcaptionskip}{0pt}
\caption{$k = 2$, $\theta = 5$}
\label{tab:heuristics-k2t5}
\scriptsize
\setlength{\tabcolsep}{1.6pt}
\setlength{\aboverulesep}{0.12ex}
\setlength{\belowrulesep}{0.12ex}
\setlength{\cmidrulesep}{0pt}
\renewcommand{\arraystretch}{0.9}
\begin{tabular}{@{}l rrrr rrrr rrrr rrrr@{}}
\toprule
& \multicolumn{4}{c}{$\theta$-heuristic}& \multicolumn{4}{c}{ACO}& \multicolumn{4}{c}{Double-greedy}& \multicolumn{4}{c}{Mapped Clique} \\
\cmidrule(lr){2-5}\cmidrule(lr){6-9}\cmidrule(lr){10-13}\cmidrule(lr){14-17}
Graph& $|U|$ & $|V|$ & $|E|$ & $t$& $|U|$ & $|V|$ & $|E|$ & $t$& $|U|$ & $|V|$ & $|E|$ & $t$& $|U|$ & $|V|$ & $|E|$ & $t$ \\
\midrule
euroroad & 5 & 5 & \textbf{23} & 0.0 & 5 & 5 & 23 & 68 & 5 & 5 & 23 & 0.0 & 5 & 5 & 23 & 0.1 \\
moreno & 5 & 5 & \textbf{23} & 0.0 & 5 & 5 & 23 & 14 & 5 & 5 & 23 & 0.0 & 5 & 5 & 23 & 0.2 \\
facebook & 5 & 5 & \textbf{23} & 0.0 & 5 & 5 & 23 & 13 & 5 & 5 & 23 & 0.0 & 5 & 5 & 23 & 0.2 \\
maayan-vidal & 5 & 3 & 13 & 0.1 & 5 & 5 & 23 & 38 & 3 & 7 & 19 & 0.3 & 5 & 5 & \textbf{23} & 0.7 \\
edit-zuwiktionary & 5 & 49 & 243 & 0.5 & 5 & 118 & 588 & 571 & 5 & 49 & 243 & 2.3 & 5 & 118 & \textbf{588} & 5.0 \\
edit-srwikiquote & 5 & 25 & \textbf{123} & 0.3 & 5 & 25 & 123 & 191 & 5 & 25 & 123 & 2.2 & 5 & 25 & 123 & 4.7 \\
\bottomrule
\end{tabular}
\end{table*}

\begin{table*}[t]
\centering
\setlength{\abovecaptionskip}{1pt}
\setlength{\belowcaptionskip}{0pt}
\caption{$k = 2$, $\theta = 8$}
\label{tab:heuristics-k2t8}
\scriptsize
\setlength{\tabcolsep}{1.6pt}
\setlength{\aboverulesep}{0.12ex}
\setlength{\belowrulesep}{0.12ex}
\setlength{\cmidrulesep}{0pt}
\renewcommand{\arraystretch}{0.9}
\begin{tabular}{@{}l rrrr rrrr rrrr rrrr@{}}
\toprule
& \multicolumn{4}{c}{$\theta$-heuristic}& \multicolumn{4}{c}{ACO}& \multicolumn{4}{c}{Double-greedy}& \multicolumn{4}{c}{Mapped Clique} \\
\cmidrule(lr){2-5}\cmidrule(lr){6-9}\cmidrule(lr){10-13}\cmidrule(lr){14-17}
Graph& $|U|$ & $|V|$ & $|E|$ & $t$& $|U|$ & $|V|$ & $|E|$ & $t$& $|U|$ & $|V|$ & $|E|$ & $t$& $|U|$ & $|V|$ & $|E|$ & $t$ \\
\midrule
euroroad & 8 & 8 & \textbf{62} & 0.0 & 8 & 8 & 62 & 64 & 8 & 8 & 62 & 0.0 & 8 & 8 & 62 & 0.2 \\
moreno & 8 & 8 & \textbf{62} & 0.0 & 8 & 8 & 62 & 68 & 8 & 8 & 62 & 0.1 & 8 & 8 & 62 & 0.2 \\
facebook & 8 & 8 & \textbf{62} & 0.0 & 8 & 8 & 62 & 64 & 8 & 8 & 62 & 0.0 & 8 & 8 & 62 & 0.2 \\
maayan-vidal & 8 & 8 & \textbf{62} & 0.0 & 8 & 8 & 62 & 63 & 8 & 8 & 62 & 0.0 & 8 & 8 & 62 & 0.2 \\
edit-zuwiktionary & 8 & 14 & \textbf{110} & 0.5 & 7 & 29 & 201 & 600 & 8 & 14 & 110 & 1.2 & 8 & 12 & 94 & 2.4 \\
edit-srwikiquote & 8 & 3 & 23 & 0.3 & 8 & 8 & \textbf{62} & 188 & 6 & 12 & 70 & 0.5 & 0 & 0 & 0 & 1.3 \\
\bottomrule
\end{tabular}
\end{table*}

\begin{table*}[t]
\centering
\setlength{\abovecaptionskip}{1pt}
\setlength{\belowcaptionskip}{0pt}
\caption{$k = 3$, $\theta = 5$}
\label{tab:heuristics-k3t5}
\scriptsize
\setlength{\tabcolsep}{1.6pt}
\setlength{\aboverulesep}{0.12ex}
\setlength{\belowrulesep}{0.12ex}
\setlength{\cmidrulesep}{0pt}
\renewcommand{\arraystretch}{0.9}
\begin{tabular}{@{}l rrrr rrrr rrrr rrrr@{}}
\toprule
& \multicolumn{4}{c}{$\theta$-heuristic}& \multicolumn{4}{c}{ACO}& \multicolumn{4}{c}{Double-greedy}& \multicolumn{4}{c}{Mapped Clique} \\
\cmidrule(lr){2-5}\cmidrule(lr){6-9}\cmidrule(lr){10-13}\cmidrule(lr){14-17}
Graph& $|U|$ & $|V|$ & $|E|$ & $t$& $|U|$ & $|V|$ & $|E|$ & $t$& $|U|$ & $|V|$ & $|E|$ & $t$& $|U|$ & $|V|$ & $|E|$ & $t$ \\
\midrule
euroroad & 5 & 5 & 22 & 0.1 & 5 & 5 & 22 & 45 & 5 & 5 & \textbf{22} & 0.0 & 5 & 5 & 22 & 0.2 \\
moreno & 5 & 1 & 4 & 0.1 & 5 & 5 & 22 & 61 & 2 & 6 & 9 & 0.1 & 5 & 5 & \textbf{22} & 0.3 \\
facebook & 5 & 1 & 3 & 0.1 & 5 & 5 & \textbf{23} & 164 & 3 & 6 & 15 & 0.1 & 5 & 5 & 22 & 0.2 \\
maayan-vidal & 5 & 3 & 13 & 0.6 & 5 & 5 & 22 & 259 & 4 & 5 & 17 & 2.5 & 5 & 5 & \textbf{22} & 3.9 \\
edit-zuwiktionary & 5 & 50 & 247 & 0.7 & 5 & 119 & 592 & 830 & 5 & 50 & 247 & 3.7 & 5 & 119 & \textbf{592} & 5.6 \\
edit-srwikiquote & 5 & 26 & \textbf{127} & 0.8 & 5 & 26 & 127 & 407 & 5 & 26 & 127 & 3.8 & 5 & 18 & 87 & 6.4 \\
\bottomrule
\end{tabular}
\end{table*}

\begin{table*}[t]
\centering
\setlength{\abovecaptionskip}{1pt}
\setlength{\belowcaptionskip}{0pt}
\caption{$k = 3$, $\theta = 6$}
\label{tab:heuristics-k3t6}
\scriptsize
\setlength{\tabcolsep}{1.6pt}
\setlength{\aboverulesep}{0.12ex}
\setlength{\belowrulesep}{0.12ex}
\setlength{\cmidrulesep}{0pt}
\renewcommand{\arraystretch}{0.9}
\begin{tabular}{@{}l rrrr rrrr rrrr rrrr@{}}
\toprule
& \multicolumn{4}{c}{$\theta$-heuristic}& \multicolumn{4}{c}{ACO}& \multicolumn{4}{c}{Double-greedy}& \multicolumn{4}{c}{Mapped Clique} \\
\cmidrule(lr){2-5}\cmidrule(lr){6-9}\cmidrule(lr){10-13}\cmidrule(lr){14-17}
Graph& $|U|$ & $|V|$ & $|E|$ & $t$& $|U|$ & $|V|$ & $|E|$ & $t$& $|U|$ & $|V|$ & $|E|$ & $t$& $|U|$ & $|V|$ & $|E|$ & $t$ \\
\midrule
euroroad & 6 & 6 & \textbf{33} & 0.0 & 6 & 6 & 33 & 64 & 6 & 6 & 33 & 0.0 & 6 & 6 & 33 & 0.1 \\
moreno & 6 & 6 & \textbf{33} & 0.0 & 6 & 6 & 33 & 21 & 6 & 6 & 33 & 0.0 & 6 & 6 & 33 & 0.2 \\
facebook & 6 & 6 & \textbf{33} & 0.0 & 6 & 6 & 33 & 20 & 6 & 6 & 33 & 0.0 & 6 & 6 & 33 & 0.2 \\
maayan-vidal & 6 & 2 & 10 & 0.2 & 6 & 6 & 33 & 54 & 3 & 8 & 21 & 0.3 & 6 & 6 & \textbf{33} & 0.5 \\
edit-zuwiktionary & 6 & 66 & \textbf{393} & 0.8 & 6 & 66 & 393 & 593 & 6 & 22 & 129 & 2.4 & 6 & 66 & 393 & 5.0 \\
edit-srwikiquote & 6 & 13 & \textbf{75} & 0.6 & 6 & 13 & 75 & 217 & 6 & 13 & 75 & 2.3 & 6 & 13 & 75 & 4.1 \\
\bottomrule
\end{tabular}
\end{table*}

\begin{table*}[t]
\centering
\setlength{\abovecaptionskip}{1pt}
\setlength{\belowcaptionskip}{0pt}
\caption{$k = 3$, $\theta = 7$}
\label{tab:heuristics-k3t7}
\scriptsize
\setlength{\tabcolsep}{1.6pt}
\setlength{\aboverulesep}{0.12ex}
\setlength{\belowrulesep}{0.12ex}
\setlength{\cmidrulesep}{0pt}
\renewcommand{\arraystretch}{0.9}
\begin{tabular}{@{}l rrrr rrrr rrrr rrrr@{}}
\toprule
& \multicolumn{4}{c}{$\theta$-heuristic}& \multicolumn{4}{c}{ACO}& \multicolumn{4}{c}{Double-greedy}& \multicolumn{4}{c}{Mapped Clique} \\
\cmidrule(lr){2-5}\cmidrule(lr){6-9}\cmidrule(lr){10-13}\cmidrule(lr){14-17}
Graph& $|U|$ & $|V|$ & $|E|$ & $t$& $|U|$ & $|V|$ & $|E|$ & $t$& $|U|$ & $|V|$ & $|E|$ & $t$& $|U|$ & $|V|$ & $|E|$ & $t$ \\
\midrule
euroroad & 7 & 7 & \textbf{46} & 0.0 & 7 & 7 & 46 & 89 & 7 & 7 & 46 & 0.0 & 7 & 7 & 46 & 0.2 \\
moreno & 7 & 7 & \textbf{46} & 0.0 & 7 & 7 & 46 & 31 & 7 & 7 & 46 & 0.0 & 7 & 7 & 46 & 0.2 \\
facebook & 7 & 7 & \textbf{46} & 0.0 & 7 & 7 & 46 & 30 & 7 & 7 & 46 & 0.0 & 7 & 7 & 46 & 0.2 \\
maayan-vidal & 7 & 7 & \textbf{46} & 0.0 & 7 & 7 & 46 & 33 & 7 & 7 & 46 & 0.0 & 7 & 7 & 46 & 0.2 \\
edit-zuwiktionary & 7 & 25 & 172 & 0.8 & 7 & 31 & \textbf{214} & 653 & 7 & 25 & 172 & 2.3 & 7 & 8 & 53 & 4.2 \\
edit-srwikiquote & 7 & 7 & \textbf{46} & 0.6 & 7 & 7 & 46 & 230 & 7 & 7 & 46 & 1.6 & 0 & 0 & 0 & 3.2 \\
\bottomrule
\end{tabular}
\end{table*}

\begin{table*}[t]
\centering
\setlength{\abovecaptionskip}{1pt}
\setlength{\belowcaptionskip}{0pt}
\caption{$k = 3$, $\theta = 8$}
\label{tab:heuristics-k3t8}
\scriptsize
\setlength{\tabcolsep}{1.6pt}
\setlength{\aboverulesep}{0.12ex}
\setlength{\belowrulesep}{0.12ex}
\setlength{\cmidrulesep}{0pt}
\renewcommand{\arraystretch}{0.9}
\begin{tabular}{@{}l rrrr rrrr rrrr rrrr@{}}
\toprule
& \multicolumn{4}{c}{$\theta$-heuristic}& \multicolumn{4}{c}{ACO}& \multicolumn{4}{c}{Double-greedy}& \multicolumn{4}{c}{Mapped Clique} \\
\cmidrule(lr){2-5}\cmidrule(lr){6-9}\cmidrule(lr){10-13}\cmidrule(lr){14-17}
Graph& $|U|$ & $|V|$ & $|E|$ & $t$& $|U|$ & $|V|$ & $|E|$ & $t$& $|U|$ & $|V|$ & $|E|$ & $t$& $|U|$ & $|V|$ & $|E|$ & $t$ \\
\midrule
euroroad & 8 & 8 & \textbf{61} & 0.0 & 8 & 8 & 61 & 84 & 8 & 8 & 61 & 0.0 & 8 & 8 & 61 & 0.2 \\
moreno & 8 & 8 & \textbf{61} & 0.0 & 8 & 8 & 61 & 88 & 8 & 8 & 61 & 0.0 & 8 & 8 & 61 & 0.2 \\
facebook & 8 & 8 & \textbf{61} & 0.0 & 8 & 8 & 61 & 73 & 8 & 8 & 61 & 0.0 & 8 & 8 & 61 & 0.2 \\
maayan-vidal & 8 & 8 & \textbf{61} & 0.0 & 8 & 8 & 61 & 70 & 8 & 8 & 61 & 0.0 & 8 & 8 & 61 & 0.2 \\
edit-zuwiktionary & 8 & 15 & 117 & 0.6 & 8 & 16 & \textbf{125} & 660 & 8 & 15 & 117 & 1.7 & 0 & 0 & 0 & 3.1 \\
edit-srwikiquote & 8 & 4 & 29 & 0.4 & 8 & 8 & \textbf{61} & 260 & 6 & 13 & 75 & 1.1 & 0 & 0 & 0 & 2.3 \\
\bottomrule
\end{tabular}
\end{table*}

\begin{table*}[t]
\centering
\setlength{\abovecaptionskip}{1pt}
\setlength{\belowcaptionskip}{0pt}
\caption{$k = 4$, $\theta = 5$}
\label{tab:heuristics-k4t5}
\scriptsize
\setlength{\tabcolsep}{1.6pt}
\setlength{\aboverulesep}{0.12ex}
\setlength{\belowrulesep}{0.12ex}
\setlength{\cmidrulesep}{0pt}
\renewcommand{\arraystretch}{0.9}
\begin{tabular}{@{}l rrrr rrrr rrrr rrrr@{}}
\toprule
& \multicolumn{4}{c}{$\theta$-heuristic}& \multicolumn{4}{c}{ACO}& \multicolumn{4}{c}{Double-greedy}& \multicolumn{4}{c}{Mapped Clique} \\
\cmidrule(lr){2-5}\cmidrule(lr){6-9}\cmidrule(lr){10-13}\cmidrule(lr){14-17}
Graph& $|U|$ & $|V|$ & $|E|$ & $t$& $|U|$ & $|V|$ & $|E|$ & $t$& $|U|$ & $|V|$ & $|E|$ & $t$& $|U|$ & $|V|$ & $|E|$ & $t$ \\
\midrule
euroroad & 5 & 1 & 2 & 0.6 & 5 & 5 & 21 & 581 & 2 & 5 & 6 & 2.0 & 5 & 5 & \textbf{21} & 1.2 \\
moreno & 5 & 1 & 2 & 0.7 & 5 & 5 & 21 & 613 & 2 & 5 & 6 & 4.5 & 5 & 5 & \textbf{21} & 5.1 \\
facebook & 5 & 4 & 19 & 1.0 & 5 & 5 & \textbf{23} & 1956 & 2 & 7 & 10 & 2.4 & 5 & 5 & 21 & 9.6 \\
maayan-vidal & 5 & 4 & 16 & 1.6 & 5 & 5 & 21 & 1018 & 4 & 6 & 20 & 42 & 5 & 5 & \textbf{22} & 61 \\
edit-zuwiktionary & 5 & 120 & \textbf{596} & 1.0 & 5 & 120 & 596 & 1012 & 5 & 51 & 251 & 26 & 5 & 120 & 596 & 12 \\
edit-srwikiquote & 5 & 27 & \textbf{131} & 1.1 & 5 & 27 & 131 & 756 & 5 & 27 & 131 & 21 & 5 & 19 & 91 & 26 \\
\bottomrule
\end{tabular}
\end{table*}

\begin{table*}[t]
\centering
\setlength{\abovecaptionskip}{1pt}
\setlength{\belowcaptionskip}{0pt}
\caption{$k = 4$, $\theta = 8$}
\label{tab:heuristics-k4t8}
\scriptsize
\setlength{\tabcolsep}{1.6pt}
\setlength{\aboverulesep}{0.12ex}
\setlength{\belowrulesep}{0.12ex}
\setlength{\cmidrulesep}{0pt}
\renewcommand{\arraystretch}{0.9}
\begin{tabular}{@{}l rrrr rrrr rrrr rrrr@{}}
\toprule
& \multicolumn{4}{c}{$\theta$-heuristic}& \multicolumn{4}{c}{ACO}& \multicolumn{4}{c}{Double-greedy}& \multicolumn{4}{c}{Mapped Clique} \\
\cmidrule(lr){2-5}\cmidrule(lr){6-9}\cmidrule(lr){10-13}\cmidrule(lr){14-17}
Graph& $|U|$ & $|V|$ & $|E|$ & $t$& $|U|$ & $|V|$ & $|E|$ & $t$& $|U|$ & $|V|$ & $|E|$ & $t$& $|U|$ & $|V|$ & $|E|$ & $t$ \\
\midrule
euroroad & 8 & 8 & \textbf{60} & 0.0 & 8 & 8 & 60 & 61 & 8 & 8 & 60 & 0.0 & 8 & 8 & 60 & 0.2 \\
moreno & 8 & 8 & \textbf{60} & 0.0 & 8 & 8 & 60 & 62 & 8 & 8 & 60 & 0.0 & 8 & 8 & 60 & 0.2 \\
facebook & 8 & 8 & \textbf{60} & 0.0 & 8 & 8 & 60 & 65 & 8 & 8 & 60 & 0.0 & 8 & 8 & 60 & 0.2 \\
maayan-vidal & 8 & 8 & \textbf{60} & 0.0 & 8 & 8 & 60 & 67 & 8 & 8 & 60 & 0.0 & 8 & 8 & 60 & 0.3 \\
edit-zuwiktionary & 8 & 16 & \textbf{124} & 0.8 & 8 & 16 & 124 & 705 & 8 & 16 & 124 & 2.4 & 0 & 0 & 0 & 4.2 \\
edit-srwikiquote & 8 & 5 & 36 & 0.7 & 8 & 8 & \textbf{60} & 288 & 7 & 8 & 52 & 1.6 & 0 & 0 & 0 & 3.3 \\
\bottomrule
\end{tabular}
\end{table*}

For each graph and each $(k, \theta)$ setting, we report the graph's size at four stages: before any reduction, after CNR, after CNR followed by a single pass of $\theta$-neighbor reduction and maximum shared neighbor edge reduction (Once), and after CNR followed by $\theta$-neighbor reduction repeated until no further changes occur, plus maximum shared neighbor edge reduction (Full). $U_k$, $V_k$, and $E_k$ give the initial side sizes and edge count in thousands. For CNR, Once, and Full, $n\%$ and $e\%$ are the percentages of vertices and edges removed, and $t$ is the wall time in seconds. Before reduction, we injected a $\theta \times \theta$ biclique with $k$ missing edges into each graph.

\begin{table*}[p]
\centering
\begin{minipage}{\textwidth}
\raggedright\scriptsize
Each table is one $(k, \theta)$ setting. A row is one graph. $U_k$ is the smaller side, $V_k$ the larger, and $E_k$ the edge count, in thousands. For common-neighbor reduction (CNR), one pass (Once), and the repeated reduction (Full), $n\%$ and $e\%$ are the percentage of nodes and edges removed and $t$ is wall time in seconds. Bold marks the largest removal on that graph. A $\theta \times \theta$ biclique with $k$ missing edges was injected before reduction.
\end{minipage}
\par\vspace{4pt}
{\scriptsize $k = 1$, $\theta = 8$\par}
\vspace{1pt}
\scriptsize
\setlength{\tabcolsep}{1.6pt}
\setlength{\aboverulesep}{0.12ex}
\setlength{\belowrulesep}{0.12ex}
\setlength{\cmidrulesep}{0pt}
\renewcommand{\arraystretch}{0.82}
\begin{tabular}{@{}l rrr rrr rrr rrr@{}}
\toprule
& \multicolumn{3}{c}{Initial}& \multicolumn{3}{c}{CNR}& \multicolumn{3}{c}{Once}& \multicolumn{3}{c}{Full} \\
\cmidrule(lr){2-4}\cmidrule(lr){5-7}\cmidrule(lr){8-10}\cmidrule(lr){11-13}
Graph & $U_k$ & $V_k$ & $E_k$ & $n\%$ & $e\%$ & $t$ (s) & $n\%$ & $e\%$ & $t$ (s) & $n\%$ & $e\%$ & $t$ (s) \\
\midrule
moreno & 0.9 & 1.6 & 2.3 & \textbf{99.4} & \textbf{97.3} & 0.0003 & \textbf{99.4} & \textbf{97.3} & 0.0005 & \textbf{99.4} & \textbf{97.3} & 0.0006 \\
facebook & 0.0 & 2.9 & 3.0 & \textbf{99.5} & \textbf{97.9} & 0.0005 & \textbf{99.5} & \textbf{97.9} & 0.0008 & \textbf{99.5} & \textbf{97.9} & 0.0009 \\
maayan-vidal & 1.6 & 2.9 & 6.8 & \textbf{99.6} & \textbf{99.1} & 0.0008 & \textbf{99.6} & \textbf{99.1} & 0.0012 & \textbf{99.6} & \textbf{99.1} & 0.0012 \\
edit-zuwiktionary & 0.2 & 1.4 & 4.2 & 91.2 & 76.4 & 0.0006 & \textbf{93.1} & \textbf{80.7} & 0.0015 & \textbf{93.1} & \textbf{80.7} & 0.0025 \\
edit-srwikiquote & 0.4 & 1.8 & 4.8 & 98.1 & 95.9 & 0.0006 & 98.2 & 96.1 & 0.0018 & \textbf{99.3} & \textbf{98.7} & 0.0020 \\
edit-vewiki & 0.5 & 1.5 & 5.2 & 88.9 & 49.8 & 0.0010 & \textbf{94.0} & \textbf{81.0} & 0.0059 & \textbf{94.0} & \textbf{81.0} & 0.0064 \\
\bottomrule
\end{tabular}
\par\vspace{3pt}
{\scriptsize $k = 2$, $\theta = 5$\par}
\vspace{1pt}
\scriptsize
\setlength{\tabcolsep}{1.6pt}
\setlength{\aboverulesep}{0.12ex}
\setlength{\belowrulesep}{0.12ex}
\setlength{\cmidrulesep}{0pt}
\renewcommand{\arraystretch}{0.82}
\begin{tabular}{@{}l rrr rrr rrr rrr@{}}
\toprule
& \multicolumn{3}{c}{Initial}& \multicolumn{3}{c}{CNR}& \multicolumn{3}{c}{Once}& \multicolumn{3}{c}{Full} \\
\cmidrule(lr){2-4}\cmidrule(lr){5-7}\cmidrule(lr){8-10}\cmidrule(lr){11-13}
Graph & $U_k$ & $V_k$ & $E_k$ & $n\%$ & $e\%$ & $t$ (s) & $n\%$ & $e\%$ & $t$ (s) & $n\%$ & $e\%$ & $t$ (s) \\
\midrule
moreno & 0.9 & 1.6 & 2.3 & 99.0 & 97.8 & 0.0002 & \textbf{99.6} & \textbf{99.0} & 0.0003 & \textbf{99.6} & \textbf{99.0} & 0.0007 \\
facebook & 0.0 & 2.9 & 3.0 & 99.5 & 98.9 & 0.0003 & \textbf{99.7} & \textbf{99.2} & 0.0005 & \textbf{99.7} & \textbf{99.2} & 0.0010 \\
maayan-vidal & 1.6 & 2.9 & 6.7 & 95.3 & 91.9 & 0.0008 & \textbf{98.2} & \textbf{96.5} & 0.0016 & \textbf{98.2} & \textbf{96.5} & 0.0027 \\
edit-zuwiktionary & 0.2 & 1.4 & 4.2 & 63.2 & 25.1 & 0.0019 & \textbf{66.1} & \textbf{30.8} & 0.0031 & \textbf{66.1} & \textbf{30.8} & 0.0049 \\
edit-srwikiquote & 0.4 & 1.8 & 4.8 & 78.7 & 45.1 & 0.0010 & \textbf{85.8} & \textbf{68.8} & 0.0036 & \textbf{85.8} & \textbf{68.8} & 0.0039 \\
edit-vewiki & 0.5 & 1.5 & 5.2 & 81.8 & 34.9 & 0.0010 & \textbf{89.5} & \textbf{70.9} & 0.0092 & \textbf{89.5} & \textbf{70.9} & 0.0089 \\
\bottomrule
\end{tabular}
\end{table*}

\begin{table*}[p]
\centering
{\scriptsize $k = 2$, $\theta = 8$\par}
\vspace{1pt}
\scriptsize
\setlength{\tabcolsep}{1.6pt}
\setlength{\aboverulesep}{0.12ex}
\setlength{\belowrulesep}{0.12ex}
\setlength{\cmidrulesep}{0pt}
\renewcommand{\arraystretch}{0.82}
\begin{tabular}{@{}l rrr rrr rrr rrr@{}}
\toprule
& \multicolumn{3}{c}{Initial}& \multicolumn{3}{c}{CNR}& \multicolumn{3}{c}{Once}& \multicolumn{3}{c}{Full} \\
\cmidrule(lr){2-4}\cmidrule(lr){5-7}\cmidrule(lr){8-10}\cmidrule(lr){11-13}
Graph & $U_k$ & $V_k$ & $E_k$ & $n\%$ & $e\%$ & $t$ (s) & $n\%$ & $e\%$ & $t$ (s) & $n\%$ & $e\%$ & $t$ (s) \\
\midrule
moreno & 0.9 & 1.6 & 2.3 & \textbf{99.4} & \textbf{97.3} & 0.0003 & \textbf{99.4} & \textbf{97.3} & 0.0004 & \textbf{99.4} & \textbf{97.3} & 0.0005 \\
facebook & 0.0 & 2.9 & 3.0 & \textbf{99.5} & \textbf{98.0} & 0.0005 & \textbf{99.5} & \textbf{98.0} & 0.0006 & \textbf{99.5} & \textbf{98.0} & 0.0007 \\
maayan-vidal & 1.6 & 2.9 & 6.8 & \textbf{99.6} & \textbf{99.1} & 0.0008 & \textbf{99.6} & \textbf{99.1} & 0.0012 & \textbf{99.6} & \textbf{99.1} & 0.0013 \\
edit-zuwiktionary & 0.2 & 1.4 & 4.2 & 83.9 & 58.7 & 0.0009 & \textbf{85.4} & \textbf{62.1} & 0.0021 & \textbf{85.4} & \textbf{62.1} & 0.0031 \\
edit-srwikiquote & 0.4 & 1.8 & 4.8 & 93.7 & 81.0 & 0.0007 & 93.7 & 81.0 & 0.0023 & \textbf{94.5} & \textbf{83.6} & 0.0048 \\
edit-vewiki & 0.5 & 1.5 & 5.2 & 87.6 & 45.8 & 0.0011 & \textbf{93.0} & \textbf{77.8} & 0.0054 & \textbf{93.0} & \textbf{77.8} & 0.0062 \\
\bottomrule
\end{tabular}
\par\vspace{3pt}
{\scriptsize $k = 3$, $\theta = 5$\par}
\vspace{1pt}
\scriptsize
\setlength{\tabcolsep}{1.6pt}
\setlength{\aboverulesep}{0.12ex}
\setlength{\belowrulesep}{0.12ex}
\setlength{\cmidrulesep}{0pt}
\renewcommand{\arraystretch}{0.82}
\begin{tabular}{@{}l rrr rrr rrr rrr@{}}
\toprule
& \multicolumn{3}{c}{Initial}& \multicolumn{3}{c}{CNR}& \multicolumn{3}{c}{Once}& \multicolumn{3}{c}{Full} \\
\cmidrule(lr){2-4}\cmidrule(lr){5-7}\cmidrule(lr){8-10}\cmidrule(lr){11-13}
Graph & $U_k$ & $V_k$ & $E_k$ & $n\%$ & $e\%$ & $t$ (s) & $n\%$ & $e\%$ & $t$ (s) & $n\%$ & $e\%$ & $t$ (s) \\
\midrule
moreno & 0.9 & 1.6 & 2.3 & 90.9 & 86.3 & 0.0003 & \textbf{99.6} & \textbf{99.0} & 0.0005 & \textbf{99.6} & \textbf{99.0} & 0.0008 \\
facebook & 0.0 & 2.9 & 3.0 & 96.9 & 94.1 & 0.0004 & \textbf{99.7} & \textbf{99.3} & 0.0005 & \textbf{99.7} & \textbf{99.3} & 0.0010 \\
maayan-vidal & 1.6 & 2.9 & 6.7 & 72.8 & 58.2 & 0.0010 & \textbf{88.8} & \textbf{79.8} & 0.0029 & \textbf{88.8} & \textbf{79.8} & 0.0045 \\
edit-zuwiktionary & 0.2 & 1.4 & 4.2 & 54.9 & 19.5 & 0.0019 & \textbf{62.2} & \textbf{25.0} & 0.0032 & \textbf{62.2} & \textbf{25.0} & 0.0053 \\
edit-srwikiquote & 0.4 & 1.8 & 4.8 & 59.9 & 26.6 & 0.0014 & \textbf{81.2} & \textbf{62.7} & 0.0053 & \textbf{81.2} & \textbf{62.7} & 0.0057 \\
edit-vewiki & 0.5 & 1.5 & 5.2 & 68.4 & 24.4 & 0.0012 & \textbf{87.3} & \textbf{65.9} & 0.012 & \textbf{87.3} & \textbf{65.9} & 0.013 \\
\bottomrule
\end{tabular}
\end{table*}

\begin{table*}[p]
\centering
{\scriptsize $k = 3$, $\theta = 6$\par}
\vspace{1pt}
\scriptsize
\setlength{\tabcolsep}{1.6pt}
\setlength{\aboverulesep}{0.12ex}
\setlength{\belowrulesep}{0.12ex}
\setlength{\cmidrulesep}{0pt}
\renewcommand{\arraystretch}{0.82}
\begin{tabular}{@{}l rrr rrr rrr rrr@{}}
\toprule
& \multicolumn{3}{c}{Initial}& \multicolumn{3}{c}{CNR}& \multicolumn{3}{c}{Once}& \multicolumn{3}{c}{Full} \\
\cmidrule(lr){2-4}\cmidrule(lr){5-7}\cmidrule(lr){8-10}\cmidrule(lr){11-13}
Graph & $U_k$ & $V_k$ & $E_k$ & $n\%$ & $e\%$ & $t$ (s) & $n\%$ & $e\%$ & $t$ (s) & $n\%$ & $e\%$ & $t$ (s) \\
\midrule
moreno & 0.9 & 1.6 & 2.3 & 98.9 & 97.4 & 0.0003 & \textbf{99.5} & \textbf{98.6} & 0.0004 & \textbf{99.5} & \textbf{98.6} & 0.0008 \\
facebook & 0.0 & 2.9 & 3.0 & 99.3 & 98.4 & 0.0004 & \textbf{99.6} & \textbf{98.9} & 0.0004 & \textbf{99.6} & \textbf{98.9} & 0.0009 \\
maayan-vidal & 1.6 & 2.9 & 6.8 & 95.2 & 91.8 & 0.0008 & \textbf{99.2} & \textbf{98.5} & 0.0013 & \textbf{99.2} & \textbf{98.5} & 0.0022 \\
edit-zuwiktionary & 0.2 & 1.4 & 4.2 & 63.4 & 25.1 & 0.0017 & \textbf{66.1} & \textbf{31.0} & 0.0029 & \textbf{66.1} & \textbf{31.0} & 0.0048 \\
edit-srwikiquote & 0.4 & 1.8 & 4.8 & 78.6 & 45.0 & 0.0010 & \textbf{85.3} & \textbf{66.6} & 0.0034 & 85.2 & 64.8 & 0.0042 \\
edit-vewiki & 0.5 & 1.5 & 5.2 & 81.7 & 34.7 & 0.0011 & \textbf{89.5} & \textbf{70.9} & 0.0074 & \textbf{89.5} & \textbf{70.9} & 0.0077 \\
\bottomrule
\end{tabular}
\par\vspace{3pt}
{\scriptsize $k = 3$, $\theta = 7$\par}
\vspace{1pt}
\scriptsize
\setlength{\tabcolsep}{1.6pt}
\setlength{\aboverulesep}{0.12ex}
\setlength{\belowrulesep}{0.12ex}
\setlength{\cmidrulesep}{0pt}
\renewcommand{\arraystretch}{0.82}
\begin{tabular}{@{}l rrr rrr rrr rrr@{}}
\toprule
& \multicolumn{3}{c}{Initial}& \multicolumn{3}{c}{CNR}& \multicolumn{3}{c}{Once}& \multicolumn{3}{c}{Full} \\
\cmidrule(lr){2-4}\cmidrule(lr){5-7}\cmidrule(lr){8-10}\cmidrule(lr){11-13}
Graph & $U_k$ & $V_k$ & $E_k$ & $n\%$ & $e\%$ & $t$ (s) & $n\%$ & $e\%$ & $t$ (s) & $n\%$ & $e\%$ & $t$ (s) \\
\midrule
moreno & 0.9 & 1.6 & 2.3 & \textbf{99.4} & \textbf{98.0} & 0.0004 & \textbf{99.4} & \textbf{98.0} & 0.0004 & \textbf{99.4} & \textbf{98.0} & 0.0008 \\
facebook & 0.0 & 2.9 & 3.0 & \textbf{99.5} & \textbf{98.5} & 0.0004 & \textbf{99.5} & \textbf{98.5} & 0.0005 & \textbf{99.5} & \textbf{98.5} & 0.0014 \\
maayan-vidal & 1.6 & 2.9 & 6.8 & 99.3 & 98.8 & 0.0006 & \textbf{99.7} & \textbf{99.3} & 0.0010 & \textbf{99.7} & \textbf{99.3} & 0.0022 \\
edit-zuwiktionary & 0.2 & 1.4 & 4.2 & 69.2 & 32.0 & 0.0015 & \textbf{73.7} & \textbf{40.6} & 0.0030 & \textbf{73.7} & \textbf{40.6} & 0.0057 \\
edit-srwikiquote & 0.4 & 1.8 & 4.8 & 84.7 & 55.2 & 0.0009 & 87.7 & 68.5 & 0.0030 & \textbf{88.1} & \textbf{70.6} & 0.0039 \\
edit-vewiki & 0.5 & 1.5 & 5.2 & 84.0 & 38.0 & 0.0009 & \textbf{91.5} & \textbf{75.5} & 0.0074 & \textbf{91.5} & \textbf{75.5} & 0.0073 \\
\bottomrule
\end{tabular}
\end{table*}

\begin{table*}[p]
\centering
{\scriptsize $k = 3$, $\theta = 8$\par}
\vspace{1pt}
\scriptsize
\setlength{\tabcolsep}{1.6pt}
\setlength{\aboverulesep}{0.12ex}
\setlength{\belowrulesep}{0.12ex}
\setlength{\cmidrulesep}{0pt}
\renewcommand{\arraystretch}{0.82}
\begin{tabular}{@{}l rrr rrr rrr rrr@{}}
\toprule
& \multicolumn{3}{c}{Initial}& \multicolumn{3}{c}{CNR}& \multicolumn{3}{c}{Once}& \multicolumn{3}{c}{Full} \\
\cmidrule(lr){2-4}\cmidrule(lr){5-7}\cmidrule(lr){8-10}\cmidrule(lr){11-13}
Graph & $U_k$ & $V_k$ & $E_k$ & $n\%$ & $e\%$ & $t$ (s) & $n\%$ & $e\%$ & $t$ (s) & $n\%$ & $e\%$ & $t$ (s) \\
\midrule
moreno & 0.9 & 1.6 & 2.3 & \textbf{99.4} & \textbf{97.4} & 0.0003 & \textbf{99.4} & \textbf{97.4} & 0.0004 & \textbf{99.4} & \textbf{97.4} & 0.0005 \\
facebook & 0.0 & 2.9 & 3.0 & \textbf{99.5} & \textbf{98.0} & 0.0004 & \textbf{99.5} & \textbf{98.0} & 0.0006 & \textbf{99.5} & \textbf{98.0} & 0.0007 \\
maayan-vidal & 1.6 & 2.9 & 6.8 & \textbf{99.6} & \textbf{99.1} & 0.0007 & \textbf{99.6} & \textbf{99.1} & 0.0012 & \textbf{99.6} & \textbf{99.1} & 0.0012 \\
edit-zuwiktionary & 0.2 & 1.4 & 4.2 & 76.8 & 43.9 & 0.0012 & \textbf{79.1} & \textbf{50.1} & 0.0025 & \textbf{79.1} & \textbf{50.1} & 0.0040 \\
edit-srwikiquote & 0.4 & 1.8 & 4.8 & 88.8 & 66.1 & 0.0008 & 89.1 & 67.1 & 0.0022 & \textbf{89.4} & \textbf{67.8} & 0.0057 \\
edit-vewiki & 0.5 & 1.5 & 5.2 & 86.0 & 41.7 & 0.0010 & \textbf{92.4} & \textbf{77.7} & 0.0046 & \textbf{92.4} & \textbf{77.7} & 0.0053 \\
\bottomrule
\end{tabular}
\par\vspace{3pt}
{\scriptsize $k = 3$, $\theta = 9$\par}
\vspace{1pt}
\scriptsize
\setlength{\tabcolsep}{1.6pt}
\setlength{\aboverulesep}{0.12ex}
\setlength{\belowrulesep}{0.12ex}
\setlength{\cmidrulesep}{0pt}
\renewcommand{\arraystretch}{0.82}
\begin{tabular}{@{}l rrr rrr rrr rrr@{}}
\toprule
& \multicolumn{3}{c}{Initial}& \multicolumn{3}{c}{CNR}& \multicolumn{3}{c}{Once}& \multicolumn{3}{c}{Full} \\
\cmidrule(lr){2-4}\cmidrule(lr){5-7}\cmidrule(lr){8-10}\cmidrule(lr){11-13}
Graph & $U_k$ & $V_k$ & $E_k$ & $n\%$ & $e\%$ & $t$ (s) & $n\%$ & $e\%$ & $t$ (s) & $n\%$ & $e\%$ & $t$ (s) \\
\midrule
moreno & 0.9 & 1.6 & 2.4 & \textbf{99.3} & \textbf{96.7} & 0.0003 & \textbf{99.3} & \textbf{96.7} & 0.0004 & \textbf{99.3} & \textbf{96.7} & 0.0008 \\
facebook & 0.0 & 2.9 & 3.1 & \textbf{99.4} & \textbf{97.4} & 0.0004 & \textbf{99.4} & \textbf{97.4} & 0.0006 & \textbf{99.4} & \textbf{97.4} & 0.0012 \\
maayan-vidal & 1.6 & 2.9 & 6.8 & \textbf{99.6} & \textbf{98.9} & 0.0006 & \textbf{99.6} & \textbf{98.9} & 0.0010 & \textbf{99.6} & \textbf{98.9} & 0.0020 \\
edit-zuwiktionary & 0.2 & 1.4 & 4.3 & 83.9 & 58.2 & 0.0008 & \textbf{84.1} & \textbf{58.8} & 0.0017 & \textbf{84.1} & \textbf{58.8} & 0.0037 \\
edit-srwikiquote & 0.4 & 1.8 & 4.9 & 93.6 & 80.6 & 0.0006 & 93.7 & 81.1 & 0.0022 & \textbf{94.4} & \textbf{83.3} & 0.0049 \\
edit-vewiki & 0.5 & 1.5 & 5.3 & 87.6 & 45.7 & 0.0009 & 93.0 & 77.9 & 0.0059 & \textbf{93.1} & \textbf{79.1} & 0.0062 \\
\bottomrule
\end{tabular}
\end{table*}

\begin{table*}[p]
\centering
{\scriptsize $k = 3$, $\theta = 10$\par}
\vspace{1pt}
\scriptsize
\setlength{\tabcolsep}{1.6pt}
\setlength{\aboverulesep}{0.12ex}
\setlength{\belowrulesep}{0.12ex}
\setlength{\cmidrulesep}{0pt}
\renewcommand{\arraystretch}{0.82}
\begin{tabular}{@{}l rrr rrr rrr rrr@{}}
\toprule
& \multicolumn{3}{c}{Initial}& \multicolumn{3}{c}{CNR}& \multicolumn{3}{c}{Once}& \multicolumn{3}{c}{Full} \\
\cmidrule(lr){2-4}\cmidrule(lr){5-7}\cmidrule(lr){8-10}\cmidrule(lr){11-13}
Graph & $U_k$ & $V_k$ & $E_k$ & $n\%$ & $e\%$ & $t$ (s) & $n\%$ & $e\%$ & $t$ (s) & $n\%$ & $e\%$ & $t$ (s) \\
\midrule
moreno & 0.9 & 1.6 & 2.4 & \textbf{99.2} & \textbf{95.9} & 0.0003 & \textbf{99.2} & \textbf{95.9} & 0.0004 & \textbf{99.2} & \textbf{95.9} & 0.0008 \\
facebook & 0.0 & 2.9 & 3.1 & \textbf{99.3} & \textbf{96.8} & 0.0004 & \textbf{99.3} & \textbf{96.8} & 0.0006 & \textbf{99.3} & \textbf{96.8} & 0.0011 \\
maayan-vidal & 1.6 & 2.9 & 6.8 & \textbf{99.6} & \textbf{98.6} & 0.0006 & \textbf{99.6} & \textbf{98.6} & 0.0009 & \textbf{99.6} & \textbf{98.6} & 0.0020 \\
edit-zuwiktionary & 0.2 & 1.4 & 4.3 & 90.9 & 75.8 & 0.0006 & \textbf{92.0} & \textbf{78.6} & 0.0014 & \textbf{92.0} & \textbf{78.6} & 0.0027 \\
edit-srwikiquote & 0.4 & 1.8 & 4.9 & 98.0 & 95.2 & 0.0005 & \textbf{99.1} & \textbf{98.0} & 0.0016 & \textbf{99.1} & \textbf{98.0} & 0.0029 \\
edit-vewiki & 0.5 & 1.5 & 5.3 & 88.7 & 49.5 & 0.0008 & \textbf{94.0} & \textbf{81.2} & 0.0077 & \textbf{94.0} & \textbf{81.2} & 0.0076 \\
\bottomrule
\end{tabular}
\par\vspace{3pt}
{\scriptsize $k = 4$, $\theta = 8$\par}
\vspace{1pt}
\scriptsize
\setlength{\tabcolsep}{1.6pt}
\setlength{\aboverulesep}{0.12ex}
\setlength{\belowrulesep}{0.12ex}
\setlength{\cmidrulesep}{0pt}
\renewcommand{\arraystretch}{0.82}
\begin{tabular}{@{}l rrr rrr rrr rrr@{}}
\toprule
& \multicolumn{3}{c}{Initial}& \multicolumn{3}{c}{CNR}& \multicolumn{3}{c}{Once}& \multicolumn{3}{c}{Full} \\
\cmidrule(lr){2-4}\cmidrule(lr){5-7}\cmidrule(lr){8-10}\cmidrule(lr){11-13}
Graph & $U_k$ & $V_k$ & $E_k$ & $n\%$ & $e\%$ & $t$ (s) & $n\%$ & $e\%$ & $t$ (s) & $n\%$ & $e\%$ & $t$ (s) \\
\midrule
moreno & 0.9 & 1.6 & 2.3 & \textbf{99.4} & \textbf{97.4} & 0.0003 & \textbf{99.4} & \textbf{97.4} & 0.0005 & \textbf{99.4} & \textbf{97.4} & 0.0005 \\
facebook & 0.0 & 2.9 & 3.0 & \textbf{99.5} & \textbf{98.0} & 0.0004 & \textbf{99.5} & \textbf{98.0} & 0.0006 & \textbf{99.5} & \textbf{98.0} & 0.0006 \\
maayan-vidal & 1.6 & 2.9 & 6.8 & 99.3 & 98.6 & 0.0008 & \textbf{99.6} & \textbf{99.1} & 0.0012 & \textbf{99.6} & \textbf{99.1} & 0.0012 \\
edit-zuwiktionary & 0.2 & 1.4 & 4.2 & 69.0 & 31.9 & 0.0017 & \textbf{73.7} & \textbf{40.8} & 0.0032 & \textbf{73.7} & \textbf{40.8} & 0.0051 \\
edit-srwikiquote & 0.4 & 1.8 & 4.8 & 84.5 & 55.1 & 0.0011 & 84.8 & 55.7 & 0.0028 & \textbf{84.9} & \textbf{56.0} & 0.0066 \\
edit-vewiki & 0.5 & 1.5 & 5.2 & 84.0 & 37.9 & 0.0012 & \textbf{91.5} & \textbf{75.6} & 0.0053 & \textbf{91.5} & \textbf{75.6} & 0.0062 \\
\bottomrule
\end{tabular}
\end{table*}

\begin{table*}[p]
\centering
{\scriptsize $k = 5$, $\theta = 8$\par}
\vspace{1pt}
\scriptsize
\setlength{\tabcolsep}{1.6pt}
\setlength{\aboverulesep}{0.12ex}
\setlength{\belowrulesep}{0.12ex}
\setlength{\cmidrulesep}{0pt}
\renewcommand{\arraystretch}{0.82}
\begin{tabular}{@{}l rrr rrr rrr rrr@{}}
\toprule
& \multicolumn{3}{c}{Initial}& \multicolumn{3}{c}{CNR}& \multicolumn{3}{c}{Once}& \multicolumn{3}{c}{Full} \\
\cmidrule(lr){2-4}\cmidrule(lr){5-7}\cmidrule(lr){8-10}\cmidrule(lr){11-13}
Graph & $U_k$ & $V_k$ & $E_k$ & $n\%$ & $e\%$ & $t$ (s) & $n\%$ & $e\%$ & $t$ (s) & $n\%$ & $e\%$ & $t$ (s) \\
\midrule
moreno & 0.9 & 1.6 & 2.3 & 98.8 & 96.3 & 0.0004 & \textbf{99.4} & \textbf{97.5} & 0.0005 & \textbf{99.4} & \textbf{97.5} & 0.0006 \\
facebook & 0.0 & 2.9 & 3.0 & 99.2 & 97.7 & 0.0006 & \textbf{99.4} & \textbf{98.0} & 0.0010 & \textbf{99.4} & \textbf{98.0} & 0.0008 \\
maayan-vidal & 1.6 & 2.9 & 6.8 & 95.2 & 91.4 & 0.0010 & \textbf{99.6} & \textbf{99.1} & 0.0016 & \textbf{99.6} & \textbf{99.1} & 0.0018 \\
edit-zuwiktionary & 0.2 & 1.4 & 4.2 & 63.0 & 24.9 & 0.0024 & \textbf{66.1} & \textbf{31.4} & 0.0040 & \textbf{66.1} & \textbf{31.4} & 0.0070 \\
edit-srwikiquote & 0.4 & 1.8 & 4.8 & 78.4 & 44.8 & 0.0015 & \textbf{80.6} & \textbf{48.0} & 0.0038 & \textbf{80.6} & \textbf{48.0} & 0.0061 \\
edit-vewiki & 0.5 & 1.5 & 5.2 & 81.5 & 34.7 & 0.0013 & \textbf{89.5} & \textbf{71.1} & 0.0068 & \textbf{89.5} & \textbf{71.1} & 0.0079 \\
\bottomrule
\end{tabular}
\par\vspace{3pt}
{\scriptsize $k = 6$, $\theta = 8$\par}
\vspace{1pt}
\scriptsize
\setlength{\tabcolsep}{1.6pt}
\setlength{\aboverulesep}{0.12ex}
\setlength{\belowrulesep}{0.12ex}
\setlength{\cmidrulesep}{0pt}
\renewcommand{\arraystretch}{0.82}
\begin{tabular}{@{}l rrr rrr rrr rrr@{}}
\toprule
& \multicolumn{3}{c}{Initial}& \multicolumn{3}{c}{CNR}& \multicolumn{3}{c}{Once}& \multicolumn{3}{c}{Full} \\
\cmidrule(lr){2-4}\cmidrule(lr){5-7}\cmidrule(lr){8-10}\cmidrule(lr){11-13}
Graph & $U_k$ & $V_k$ & $E_k$ & $n\%$ & $e\%$ & $t$ (s) & $n\%$ & $e\%$ & $t$ (s) & $n\%$ & $e\%$ & $t$ (s) \\
\midrule
moreno & 0.9 & 1.6 & 2.3 & 90.7 & 84.9 & 0.0005 & \textbf{99.4} & \textbf{97.5} & 0.0007 & \textbf{99.4} & \textbf{97.5} & 0.0007 \\
facebook & 0.0 & 2.9 & 3.0 & 96.6 & 92.7 & 0.0006 & \textbf{99.4} & \textbf{97.9} & 0.0009 & \textbf{99.4} & \textbf{97.9} & 0.0010 \\
maayan-vidal & 1.6 & 2.9 & 6.8 & 72.7 & 57.8 & 0.0020 & \textbf{95.9} & \textbf{92.7} & 0.0029 & \textbf{95.9} & \textbf{92.7} & 0.0035 \\
edit-zuwiktionary & 0.2 & 1.4 & 4.2 & 54.9 & 19.3 & 0.0031 & \textbf{62.2} & \textbf{25.6} & 0.0050 & \textbf{62.2} & \textbf{25.6} & 0.0092 \\
edit-srwikiquote & 0.4 & 1.8 & 4.8 & 59.8 & 26.4 & 0.0021 & \textbf{70.4} & \textbf{36.8} & 0.0065 & \textbf{70.4} & \textbf{36.8} & 0.012 \\
edit-vewiki & 0.5 & 1.5 & 5.2 & 68.1 & 24.3 & 0.0018 & \textbf{87.3} & \textbf{66.9} & 0.011 & \textbf{87.3} & \textbf{66.9} & 0.012 \\
\bottomrule
\end{tabular}
\end{table*}

\end{document}